\documentclass[twocolumn]{aastex701}

\usepackage{enumitem}

\begin{document}

\title{JADES: How Star Formation Histories Trend with Large-Scale Environment Across $0.1 < z < 14$} 

\author[orcid=0009-0000-5273-7870]{Tristen Shields}
\affiliation{Steward Observatory, University of Arizona, 933 N Cherry Ave, Tucson, AZ, 85721, USA}
\affiliation{Department of Astronomy, Yale University, 219 Prospect St, New Haven, CT, 06520, USA}
\email[show]{tristen.shields@yale.edu}  

\author[orcid=0000-0003-3307-7525]{Yongda Zhu}
\affiliation{Steward Observatory, University of Arizona, 933 N Cherry Ave, Tucson, AZ, 85721, USA}
\email{yongdaz@arizona.edu}

\author[orcid=0000-0002-7893-6170]{Marcia Rieke}
\affiliation{Steward Observatory, University of Arizona, 933 N Cherry Ave, Tucson, AZ, 85721, USA}
\email{mrieke@gmail.com}

\author[orcid=0000-0002-8651-9879]{Andrew J. Bunker}
\affiliation{Department of Physics, University of Oxford, Denys Wilkinson Building, Keble Road, Oxford OX1 3RH, UK}
\email{andy.bunker@physics.ox.ac.uk}

\author[orcid=0009-0009-8105-4564]{Qiao Duan}
\affiliation{Kavli Institute for Cosmology, University of Cambridge, Madingley Road, Cambridge, CB3 0HA, UK}
\affiliation{Cavendish Laboratory, University of Cambridge, 19 JJ Thomson Avenue, Cambridge, CB3 0HE, UK}
\email{qd231@cam.ac.uk}


\author[orcid=0000-0003-4565-8239]{Kevin Hainline}
\affiliation{Steward Observatory, University of Arizona, 933 N Cherry Ave, Tucson, AZ, 85721, USA}
\email{kevinhainline@arizona.edu}


\author[orcid=0000-0002-0984-7713]{Yurina Nakazato}
\affiliation{Center for Computational Astrophysics, Flatiron Institute, 162 5th Avenue, New York, NY 10010, USA}
\email{ynakazato@flatironinstitute.org}

\author[orcid=0000-0001-9262-9997]{Christopher N. A. Willmer}
\affiliation{Steward Observatory, University of Arizona, 933 N Cherry Ave, Tucson, AZ, 85721, USA}
\email{cnaw@as.arizona.edu}

\begin{abstract}
Observations from JWST have revealed that high redshift galaxies go through bursts and quiescent periods in their star formation histories (SFHs). It is well-known that observed properties of galaxies are correlated with their environment, with star formation (and possibly bursty star formation) being among them. In this work, we use a simulation-based inference (SBI) approach for SED fitting to infer the SED parameters for $\sim$105,000 galaxies within the GOODS-S field with photometric redshifts $0.1 < z < 14$. We train an SBI model to infer physical galaxy parameters from integrated photometry in 17 JWST/NIRCam filters, with the flexibility to account for missing coverage in different filters. Using the ``dense basis'' non-parametric SFHs to measure star formation averaged on different timescales, and weighted Gaussian kernel density estimation (KDE) with boundary correction to measure galaxy environment, we explore how star formation and the burstiness of SFHs correlate with environment across redshift and stellar mass. Stellar mass trends positively with environment at all redshifts. We find evidence for environmental quenching at $z < 2$ and $M_\star > 10^8 M_{\odot}$, while specific star formation trends positively with the environment at most stellar masses at $2 < z < 3$. The burstiness of SFHs, defined as the ratio of SFR in the last 10 Myr to the last 100 Myr, trends positively with the environment at low masses ($M_{\star} < 10^{7.5} M_{\odot}$) for redshifts $z < 3$, and at masses $10^7 < M_{\star} < 10^9 M_{\odot}$ for redshifts $z > 3$. 
\end{abstract}


\section{Introduction}
\label{sec:intro}

Observed properties of galaxies (e.g. stellar mass and star formation rate [SFR]) are often correlated with their environment (traditionally quantified by density contrast, $\delta = \sigma/\bar{\sigma} - 1$, where $\sigma$ is the surface density of galaxies and $\bar{\sigma}$ is the average surface density of galaxies). Studies of the local Universe ($z \sim 0$) show that early-type passive galaxies tend to reside in dense environments, while late-type and star-forming galaxies are typically found in underdense environments \citep{butcher_oemler_effect1978, Dressler1980, Balogh2004, Kauffmann2004, Peng2010, Woo2013, Shi2024, Taamoli2024}. However, at redshifts higher than $z \sim 2$, there is evidence for a reversal in this trend such that galaxies in denser environments have higher rates of star formation, and environmental quenching becomes less efficient \citep{MAHALO_2018, CANDELS_env2020, Shi2024, Taamoli2024, Li2025}. In simulations, the quenching of massive galaxies at $z \lesssim 2$ can be strongly tied to AGN feedback, while environment matters most for low-mass satellites \citep{goubert2025}. To isolate environmental effects, we study galaxies down to $M_\star = 10^6\,M_\odot$ and exclude known AGN (Section \ref{subsec:selection}). 

Recent semi-analytical models \citep{faucher2018}, simulations \citep{sun2023_burst, sun2023_obs, dome2024}, and observations \citep{looser2023} have found that galaxies at higher redshift and lower mass experience brief periods of intense star formation (``bursts") followed by periods of temporary quiescence (``mini-quenching") when compared with their lower-redshift and higher-mass counterparts. In cosmological simulations, mini-quenching occurs in galaxies with $M_\star = 10^7$--$10^9\,M_\odot$ at $z = 4$--8 \citep{dome2024}, and JWST has found galaxies with recently suppressed star formation up to $z \approx 11$ \citep{looser2024, covelo_paz2026, looser_OASIS, harikane2026}. 

Such bursty star formation histories (SFHs) are particularly important for observing high redshift ($z \gtrsim 5$) galaxies, since many are selected based off of rest-frame ultraviolet (rest-UV) colors which are sensitive to star formation on $\sim$100 Myr timescales. For this reason, bursts in star formation greatly affect the observability of these high redshift galaxies \citep{sun2023_obs}. Simulations indicate that the main physical catalysts for bursty star formation are gas inflow fluctuations, stellar feedback, and environmental effects (e.g. mergers) in the mass range of $M_*=10^7-10^9 M_{\odot}$ \citep{dome2024, azartash2024, deng2025, kang2025, sultan2026}. Analytical models of galaxy evolution predict that burstiness past $z \gtrsim 1$ is due to an inability to balance stellar feedback with gravity \citep{FG13, faucher2018}. The observed merger rate increases up to $z \sim 6$, which may lead to enhanced star formation on longer timescales \citep{romano2021, conselice2022, puskas2025_merger_rate, puskas2025_sf_enhancement, duan2025, duan_merger2026}. 
At $z \gtrsim 4$, galaxy-galaxy interactions are found to be a possible cause of bursty star formation \citep{Asada2024, kiyota2025}. Mergers occur in all environments, and the effect of large-scale density is less clear. At $4.5 < z < 10$, galaxies in overdense regions show enhanced SFRs \citep{Li2025}, but spectroscopy of protoclusters at $z \approx 7.7$--7.9 gives mixed results on whether their members differ from field galaxies \citep{osone2026, witten2026}. Testing these predictions observationally by determining how these cycles of bursts and quenching in star formation relate to a galaxy's environment is important to understanding the formation and evolution of galaxies at ever-higher redshifts. 

To investigate how SFHs vary across environment, stellar mass, and redshift in the GOODS-S field, SED fitting must be performed efficiently for $\sim$100,000 galaxies, which presents challenges when using traditional Bayesian SED-fitting codes [e.g. \texttt{bagpipes} \citep{BAGPIPES2018} and \texttt{prospector} \citep{prospector}], namely, computational time and power. Therefore, this work utilizes simulation-based inference (SBI), also known as ``likelihood-free inference'' and ``implicit likelihood inference'' \citep{SBI_2020}. This method has been shown to provide a $\sim$1700$\times$ speedup over the aforementioned traditional SED-fitting codes \citep{synference2026}. We implement this SED-fitting approach through the Python framework \texttt{synference} \citep[][hereafter TH26]{synference2026}, which trains SBI models based on simulated galaxies via the code \texttt{synthesizer} \citep{synthesizer2026}. 

In this work, we present a catalog of SED parameters from the ``Dense Basis'' non-parametric SFH \citep{DenseBasis2019} (following TH26) for $\sim$100,000 galaxies with photometric redshifts $0.1 < z < 14$ in the Great Observatories Origins Deep Survey (GOODS-S) field \citep{GOODS-S}, all inferred with a SBI model trained via \texttt{synference} on a set of 16 JWST/NIRCam filters. We explore how these inferred parameters correlate with density contrast $\log(1 + \delta)$ at fixed redshift and stellar mass, where density contrast is calculated for the GOODS-S field via weighted Gaussian kernel density estimation (KDE), similar to the methods of \cite{CANDELS_env2020} and \cite{COSMOS_env_2026}. 

This work is organized as follows: in Section \ref{sec:data}, we describe the observational data used throughout this work, including the photometric catalog (Section \ref{subsec:photometry}) and photometric redshifts (Section \ref{subsec:redshifts}). In Section \ref{sec:methods}, we discuss the methods used to train our SBI models (Section \ref{subsec:SBI}), select the galaxies to perform inference on (Section \ref{subsec:selection}), and calculate the density field in GOODS-S (Section \ref{subsec:KDE}). In Section \ref{sec:results}, we present the results of our SED fitting, including the accuracy of our model when applied to real photometry (Section \ref{subsec:accuracy}), how stellar mass correlates with environment (Section \ref{subsec:st_mass}), how star formation on 100 Myr timescales correlates with environment (Section \ref{subsec:sf_env}), and how the burstiness of SFHs correlates with environment (Section \ref{subsec:burst_env}). We discuss our results in Section \ref{sec:discussion} and summarize them in Section \ref{sec:Summary}.

All magnitudes used in this paper use the AB system \citep{oke_gunn1983}. Uncertainties are quoted as 68\% confidence intervals, unless otherwise stated. Throughout this work, we report vacuum wavelengths and adopt a standard flat $\Lambda$CDM cosmology from \cite{Planck_collab2020} ($H_0 = 67.4$ km s$^{-1}$ Mpc$^{-1}$, $\Omega_{\rm m} = 0.315$).

\section{Observational Data}
\label{sec:data}

\subsection{Photometry}
\label{subsec:photometry}
This work uses deep infrared imaging from JWST/NIRCam in the GOODS-S field \citep{GOODS-S}. All data used are photometric with 17 infrared bands from NIRCam (F070W, F090W, F115W, F150W, F162M, F182M, F200W, F210M, F277W, F300M, F335M, F356W, F410M, F430M, F444W, F460M, and F480M). These filters collectively cover wavelengths from 0.6-5.0 microns. 

The JWST/NIRCam data were primarily obtained as part of the JWST Advanced Deep Extragalactic Survey \citep[JADES;][]{Rieke2020, Bunker2020, eisenstein2023, rieke2023, johnson_DR5, robertson_DR5_catalog} program IDs (PIDs) 1180, 1210, 1286, 1287, 3215, and 6541. In addition, photometric data from the following additional JWST programs were used: PEARLS \citep[PID 1176;][]{windhorst2017}, Mid-Infrared Instrument (MIRI) Deep Imaging Survey \citep[MIDIS; PID 1283;][]{MIRI_HUDF2024}, First Reionization Epoch Spectroscopic COmplete Survey \citep[FRESCO; PID 1895;][]{oesch2023}, JWST Extragalactic Medium-band Survey \citep[JEMS; PID 1963;][]{jems2023}, Next Generation Deep Extragalactic Exploratory Public (NGDEEP) Survey \citep[PID 2079;][]{ngdeep2024}, PID 2198 \citep{barrufet2021}, PANORAMIC survey \citep[PID 2514;][]{panoramic2025}, ALESS-JWST \citep[PID 2516;][]{jwst_prop2516}, BEACON \cite[PID 3990;][]{jwst_prop3990}, JADES Origins Field \citep[PID 4540;][]{eisenstein_JOF2025}, Observing All phases of StochastIc Star formation (OASIS) \citep[PID 5997;][]{looser_OASIS}, and the Slitless Areal Pure-Parallel HIgh-Redshift Emission Survey \citep[SAPPHIRES; PID 6463;][]{sun_SAPPHIRES2025}. 

For a detailed description of the JADES JWST/NIRCam imaging data reduction and mosaicing, consult \cite{tacchella2023} and \cite{johnson_DR5}. The JWST/NIRCam source detection is detailed in \cite{robertson2023, robertson_DR5_catalog}. The main steps are stacking six image mosaics (F200W, F277W, F335M, F356W, F410M, and F444W) using the corresponding error images and inverse-variance weighting to produce a single detection image. Within this detection image, a source catalog is constructed by selecting contiguous regions of greater than 5 pixels with a signal-to-noise ratio (SNR) of $>3$ and applying the \texttt{SExtractor} \citep{SExtractor_1996} deblending algorithm \citep{photutils2022}. Photometry convolved to the PSF of F444W is then performed at the source centroids in all of the aforementioned photometric bands from JWST/NIRCam (with the exception of the F430M, F444W, F460M, and F480M bands) with circular ($0.1^{\prime\prime}-0.5^{\prime\prime}$ radius) apertures and elliptical Kron apertures (Kron parameters 1.2 and 2.5). Throughout this work, two apertures are utilized from the photometric catalog: the $0.1^{\prime\prime}$ radius circular aperture (hereafter ``CIRC1'') and the elliptical Kron parameter 2.5 aperture (hereafter ``KRON''). Photometric uncertainties in the catalog are estimated by placing random apertures across regions of the image mosaics to compute a flux variance. To account for differing depths across the fields, these random apertures are collected into percentiles based on their location's exposure time, which are then used to determine the sky-noise contribution to the flux uncertainty for each object.

\subsection{Redshifts}
\label{subsec:redshifts}

\begin{figure}
    \centering
    \includegraphics[width=1\linewidth]{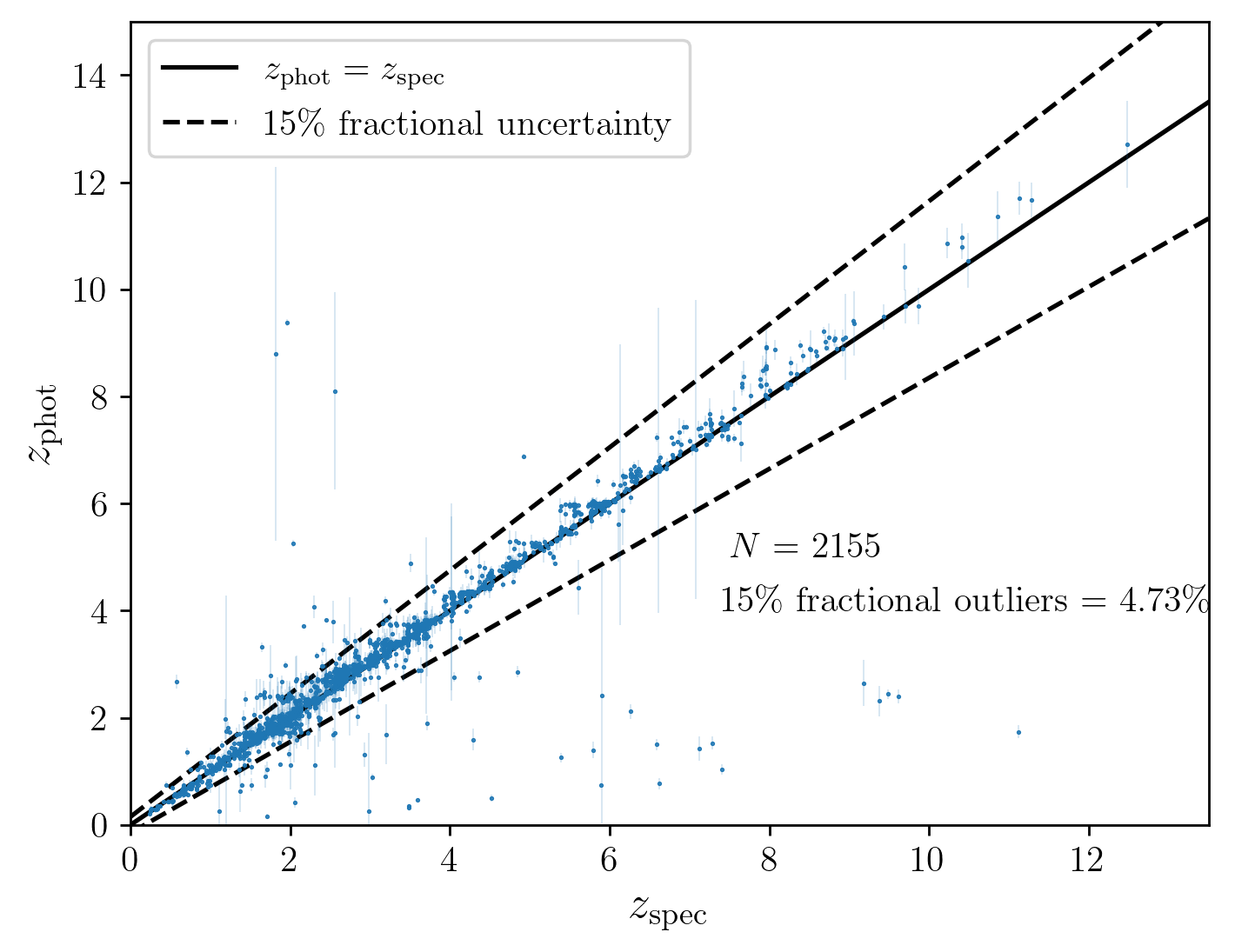}
    \caption{For the subsample of the photometric catalog (Section \ref{subsec:photometry}) with at least 6 NIRCam detections, $\sim$2000 galaxies have a spectroscopic redshift from NIRSpec's Data Release 4 \citep{NS_DR4_2026, NIRSpec_DR4_II}. For these galaxies, we plot $z_{\rm phot}$ against $z_{\rm spec}$, with the blue data points representing $z_{\rm peak}$ derived from EAZY photometric redshifts fitted from the CIRC1 aperture (our fiducial redshift) and the errorbars representing the estimated Gaussian standard deviation $\sigma_z = (z_{84} - z_{16}) / 2$. The solid black line shows where $z_{\rm spec} = z_{\rm phot}$, while the dashed black lines represent 15\% fractional uncertainty, $z_{\rm phot} \pm 0.15(1 + z_{\rm spec})$. Only $\sim 5\%$ of objects have $z_{\rm peak}$ outside the dashed lines, referred to as ``15\% fractional outliers''.}
    \label{fig:spec_vs_phot_z}
\end{figure}

For redshifts, we use an internal JADES catalog of photometric redshifts derived in the same manner as \cite{kevin_photoz_24} and \cite{kevin_photoz_DR5_26}. The photometric redshift catalog is constructed using \texttt{eazy-py}, a Python wrapper of the code \texttt{EAZY} \citep{EAZY}. The catalog applies \texttt{eazy-py} to the ``CIRC1'' photometry catalog described in \ref{subsec:photometry}. We adopt $z_{\rm peak}$, the redshift at which the probability distribution function (PDF) produced by \texttt{EAZY} is at its maximum value, as our fiducial redshift. Our fiducial redshift uncertainties are approximated as a Gaussian centered around $z_{\rm peak}$ with a standard deviation $\sigma_z = (z_{84} - z_{16}) / 2$, where $z_{84}$ and $z_{16}$ are the redshifts at the 16th and 84th percentiles, respectively, of the \texttt{EAZY} PDF produced for each galaxy. This choice is made to follows the KDE procedure of \cite{yongda_densities_2025} and \cite{COSMOS_env_2026}. However, this is an approximation of the true $p(z)$ produced by EAZY, which can be non-Gaussian. 

Out of the $\sim$200,000 objects in the photometric catalog with at least 6 NIRCam detections, 2,155 objects ($\sim$1\%) have a spectroscopic redshift $z_{\rm spec}$ from NIRSpec data release 4 \citep{NS_DR4_2026, NIRSpec_DR4_II}. We use $z_{\rm peak}$ as our fiducial redshift for these objects regardless of spectroscopic confirmation so that our weighted KDE approach to calculating density contrast in Section \ref{subsec:KDE} maintains uniformity across the whole GOODS-S field. To characterize the accuracy of the photometric redshift catalog, we show $z_{\rm phot} = z_{\rm peak} \pm \sigma_z$ against $z_{\rm spec}$ in Figure \ref{fig:spec_vs_phot_z}, showing that only $\sim 5\%$ of the subsample have greater than 15\% fractional uncertainties. Therefore, we argue that our photometric redshifts are sufficiently accurate for describing large-scale statistical trends in the GOODS-S field across the redshift range $0.1 < z < 14$ \citep[also see][]{kevin_photoz_24, kevin_photoz_DR5_26}.

\section{Methods}
\label{sec:methods}
Here, we describe the methods in creating our catalog of inferred SED parameters for $\sim$100,000 galaxies across redshifts $0.1 < z < 14$, as well as how we define ``environment'' for each galaxy. This involves first creating and training our SBI model with \texttt{synference} (Section \ref{subsec:SBI}). Then, from the catalogs described in Section \ref{sec:data}, we derive an input catalog of objects that have at least 10 detections in the NIRCam filters among our filter set and SNR $> 5$ in the F444W filter, to which our SBI model is applied (Section \ref{subsec:selection}). Finally, we detail our Gaussian KDE procedure to estimate $\delta = \sigma/\bar{\sigma} - 1$ for each galaxy in the field (Section \ref{subsec:KDE}). 

\subsection{Simulation-Based Inference: The Model}
\label{subsec:SBI}
Unlike the aforementioned traditional SED-fitting codes, SBI circumvents using an explicit likelihood function by using statistical mapping between observations and simulated data based on Bayesian statistics. This is achieved by using a neural network as a neural density estimator (NDE). The resulting key advantage is that SBI performs ``amortized'' posterior inference, i.e. once a neural network is trained on a complete set of simulated observations, it can infer SED parameters (e.g. stellar mass, age, SFR) from the photometry of a galaxy almost instantaneously. SBI techniques have successfully fit the SEDs of individual galaxies from observed photometry and spectroscopy \citep{hahn2022, khullar2022, wang2023, fischbacher2025}, including in a spatially-resolved manner \citep{I-N2025}.

In TH26, a model is trained on JADES galaxies across 14 HST/ACS and JWST/NIRCam filters (named ``Model 1''), successfully recovering inferred parameters from their observed SEDs. The SBI model built in this work uses many of the same physical assumptions, models, and parameter ranges as that of ``Model 1'', but with a different filter set and the flexibility to infer parameters from SEDs with missing data, which is ideal for fitting a catalog of galaxies in a field where depth and filter coverage vary.

TH26 presents a detailed outline of the theory and implementation of SBI in galaxy SED-fitting, for which we present a brief summary here.

Bayes' theorem states

\begin{equation}
    \label{eq:bayes_theorem}
    p(\theta | x) = \frac{p(\theta) p(x|\theta)}{p(x)},
\end{equation}
where, in this work, $x$ represents galaxy photometry (simulated or observed), $\theta$ represents the desired physical galaxy parameters (e.g. stellar mass, SFR, age), $p(x|\theta)$ is the likelihood, and $p(x)$ is the evidence. Often in the case of SED fitting for galaxy photometry, we have a simulator that can generate the data $x$, and a prior over model parameters $p(\theta)$, but no tractable likelihood function $p(\textup{spectrum}|\theta)$. Traditional SED fitting, therefore, involves integration over complex models to find the likelihood function analytically, which is often impractical for large catalogs of galaxies. 

Simulation-based inference (SBI) instead takes many simulations ($\theta_i$, $x_i$) and uses neural networks to learn probability distributions from these samples directly. Therefore, with a complete and robust set of simulations covering the desired parameter space, SBI circumvents the need for an analytical likelihood function $p(x|\theta)$ and the aforementioned complex integration. These learned distributions can then be used to perform rapid (``amortized'') inference of the model parameters on real photometry.

\texttt{Synference} implements SBI to train models and apply them to observations in the following stages:
\begin{itemize}
    \item \textbf{Simulation:} A forward model is used to generate a comprehensive library of simulated observations ($x$) and their corresponding physical parameters ($\theta$).
    \item \textbf{Feature engineering:} The raw simulation library is processed to create a training-ready data set. This includes the selection of photometric filters, wavelength range, and resolution, as well as the application of a realistic noise model to the simulated photometry.
    \item \textbf{Training and validation:} An SBI model is trained on the engineered feature set, and its performance is evaluated and quantified using a number of metrics.
    \item \textbf{Inference:} The trained model is then applied to observations, i.e. it infers physical parameters from the photometry.
\end{itemize}

Here, we outline the first three steps for the SBI model used in this work. The fourth step is presented in our results (Section \ref{sec:results}).

\subsubsection{Simulation}

\begin{table*}
    \centering
    \begin{tabular}{c|c|c}
       Parameter  & Prior/Fixed $\in$ [value/range] & Description \\ \hline
       $z$ & Uniform $\in$ [0.1, 14] (input) & Redshift \\
       $\log(M_\star / M_{\odot})$  & $\log_{10}\in$ [6, 12]& Stellar mass\\
       $\log(A_V / [\textup{AB mag}])$  & $\log_{10}\in$ [-3.0, 0.7] & V-band dust attenuation\\
       $\log(Z / Z_{\odot})$  & $\log_{10}\in$ [-4.0, -1.3] & Stellar metallicity where $\log(Z / Z_{\odot}) = -1.7$\\
       $\log$(sSFR / yr$^{-1}$)  & $\log_{10}\in$ [-12, -7] & Specific SFR ($\log$ SFR - $\log M_{\star})$\\
       $t_{25/50/75}$  & Uniform $\in$ [0, 1] & Lookback times at which 25\%, 50\%, and 75\% of stellar mass\\
        &   & forms, respectively, normalized to the age of the\\
         & & Universe at $z$, with the requirement $t_{75} < t_{50} < t_{25}$\\ \hline
       $\log U$  & Fixed, -2 & Ionization parameter\\
       $f_{\rm esc}$  & Fixed, 0.0 & Escape fraction of ionizing photons\\
       $f_{\rm esc, Ly\alpha}$  & Fixed, 0.1 & Escape fraction of Lyman $\alpha$ photons\\
       $n$  & Fixed, -0.7 & Power-law slope of \cite{calzetti_dust} dust attenuation curve\\
       $T_{\rm dust}$  & Fixed, 40 K & Dust temperature (Greybody)\\
       $\beta$  & Fixed, 1.5 & Dust emissivity (Greybody)\\
       $\alpha$  & Fixed, 1 & Dirichlet concentration parameter for the Dense Basis SFH\\
    \end{tabular}
    \caption{Chosen parameters and prior ranges for the SBI model. The parameter symbols are in the lefthand column, the prior (or value, if fixed) is in the middle column, and the parameter description is in the righthand column. Generated and fixed parameters are separated by a solid, horizontal line. Redshift $z$ is an input parameter; the model does not infer redshift, and instead treats it as an already-known quantity. All other generated parameters will be inferred by the model.}
    \label{tab:priors}
\end{table*}

For forward modeling, \texttt{synference} uses the code \texttt{synthesizer} \citep{synthesizer2026}, which provides a framework for generating astrophysical observables, including galaxy SEDs/spectra given input models and parameters. \texttt{synthesizer} is compatible with many different models for stellar emission, initial mass function (IMF), nebular emission, dust attenuation and re-emission, intergalactic medium (IGM) attenuation and SFH. 

Our choices for these models loosely follow those of TH26's ``Model 1'', as these choices have already been shown to successfully recover the parameters of galaxies in GOODS-S with JADES data \cite[see][]{synference2026}. Stellar emission is modeled using the BPASS v2.2.1 stellar population synthesis (SPS) grids \citep{BPASS2018}. From the grid, spectra with a constant resolution of $R = 300$ and a wavelength range of 0.4 to 5.0 microns are loaded (restricting the SPS grid to the relevant wavelength range can save memory and processing time). A Chabrier IMF \citep{IMF2003} is assumed, and nebular emission is included at a fixed ionization parameter $\log U = -2$. Dust attenuation is modeled as a single-component \cite{calzetti_dust} curve with a fixed slope of -0.7. Dust emission is modeled as a Greybody with a fixed temperature of $T = 40$ K and fixed emissivity of $\beta = 1.5$. IGM attenuation is modeled using \cite{IGM2014}. These parameters can evolve with redshift, but we fix them because they are difficult to constrain with photometry alone. For example, the ionization parameter $\log U$ is largely degenerate with SFR, and is better constrained with spectra. 

Non-parametric forms of SFHs are better at capturing cycles of bursts and quenching, as well as inside-out vs outside-in star formation and assembly, when compared with parametric forms \citep{nonparam_SFH2019}. Following the choices of TH26 and \cite{I-N2025}, our model uses the ``Dense Basis'' non-parametric SFH \citep{DenseBasis2019} with four parameters: the lookback times at which a galaxy has formed 25\%, 50\%, and 75\% of its stellar mass normalized to the age of the Universe at its redshift ($t_{25}$, $t_{50}$, and $t_{75}$, respectively) and a decoupled recent SFR parameter representing the instantaneous SFR at the epoch of observation (simply denoted as `SFR' or `logSFR' throughout this work). It should be noted that, in the Dense Basis framework, more than three lookback times can be included to better capture complex periods of burstiness and quenching in a galaxy's SFH, but the inclusion of more than three can complicate training and inference for the SBI model \citep{synference2026}.

Prior ranges are also kept mostly the same from TH26 and are summarized in Table \ref{tab:priors}. The model will infer stellar mass, dust attenuation, and metallicity from Table \ref{tab:priors} in addition to the four Dense Basis SFH parameters ($t_{25}$, $t_{50}$, $t_{75}$, SFR). Although the prior on dust attenuation is given in log10 space, the model will perform inference of dust attenuation in linear space, which we find improves the accuracy of SED recovery on real photometry. In addition, $\texttt{synference}$ provides the option to train the model to infer other derived parameters not used in generating the training library, of which we choose mass-weighted age $t_{\rm MW}$ and star formation averaged over the last 10 and 100 Myr before the epoch of observation (SFR$_{10}$ and SFR$_{100}$, respectively). These extra parameters are included because the Dense Basis quartile times themselves are difficult to infer through SBI, since different combinations of them can produce similar SFHs. It is more useful and accurate to infer SFH summary parameters like SFR$_{10/100}$ and $t_{\rm MW}$, which can be accurately inferred through SBI. Additionally, training the model to directly infer the averaged SFR over the timescales 10 Myr and 100 Myr allows for the calculation of a galaxy's ``burstiness'' in the way in which it is typically defined (the ratio SFR$_{10}$/SFR$_{100}$).

The prior on redshift $z$ in Table \ref{tab:priors} is used to generate simulated galaxies, but redshift will not be inferred by the model. Redshift is instead taken as a known quantity and is held fixed during inference. When applied to real observations, our model will take in our fiducial redshift for that galaxy (see Section \ref{subsec:redshifts}). 

With the chosen models, parameters, and priors, we then generate a library of simulated galaxies for the model to train on. Using Latin Hypercube sampling \citep{LHC2000}, we create a library of $2\times10^6$ simulated galaxies spanning the desired parameter space described in Table \ref{tab:priors} and including the aforementioned derived parameters in that parameter space. We train our model on twice as many simulated galaxies as TH26's Model 1 to account for simulating missing data across our 17 filters. \texttt{Synthesizer} is then used to compute the noiseless SEDs of each of these simulated galaxies. 

\subsubsection{Feature Engineering}
Once the model library has been generated, containing $2 \times 10^6$ simulated SEDs of galaxies spanning the desired parameter space, we must now specify the observational filters, wavelength range, and noise modeling. 

The choices made in building our model have mirrored those of TH26 thus far, but the major differences in our model are the addition of 8 JWST/NIRCam filters, many of which are medium band, the exclusion of HST filters, and including observations with non-detections in the model's training. The exclusion of HST filters is implemented to maintain uniform noise modeling, as the HST fluxes in the catalog are significantly more noisy than the JWST/NIRCam fluxes. The model photometry in each filter (both flux and flux error) is converted to asinh magnitudes for numerical stability in the SBI training (for definitions, see TH26 Section 4.1). 

The input vector for the model then has 35 components: asinh magnitudes in the 17 filters, asinh magnitude errors in the 17 filters, and redshift. One disadvantage of using SBI in galaxy SED fitting is that it performs best with a fixed input vector. However, in large fields such as GOODS-S, many filters only cover a fraction of the survey area, leaving many galaxies with no coverage in certain filters. These missing filters can be imputed by different methods (e.g. MCMC sampling), but this is computationally expensive. We instead choose to train our model with missing filters, i.e. withhold certain fluxes from the model library during training. 

\texttt{Synference} gives the option to simulate missing fluxes by inputting a number of missing data masks, from which the training samples from evenly during model training. Out of the $\sim$100,000 galaxies in our SED fitting catalog (Section \ref{subsec:selection}), there are $\sim$1,100 unique missing data masks, i.e. combinations of detections among our 17 filters. To reflect the real distribution of these missing data masks in our catalog, all $\sim$100,000 masks are sampled from evenly during training on simulated photometry. 

The simulated photometry in the model library is noiseless, but we want to construct a feature array that has a noise model realistically matching the uncertainties of our photometric catalog. TH26 creates a noise model fit for Kron photometry in JADES data using per-filter fluxes and errors from their observational catalog. We follow their procedure for our noise model using our photometric catalog from Section \ref{subsec:photometry}: for a given filter with fluxes and errors given in asinh magnitudes, they are uniformly distributed into 20 magnitude bins. For each bin, the mean and standard deviation are computed and used to define two linear interpolators to predict the simulated flux and associated error given an input magnitude. For more details on this procedure, see TH26 Section 4.2.

\subsubsection{Training and Validation}
To train an SBI model, there are many hyperparameters affecting the model's architecture (e.g. choice of NDE, depth and width of neural network) that must be chosen. For the training of our model, we use the \texttt{LtU-ILI} backend \citep{LtU-ILI2024} and the neural spline flow \citep[NSF;][]{NSF2019} as our NDE. TH26 finds the optimal configuration of these hyperparameters for their ``Model 1'', performing 3000 parallel trials and sampling a large vector space in these hyperparameters. Although their optimal configuration applies to a slightly different model with only 14 HST and JWST filters and no simulated missing data, we find that their optimal configuration is suitable for our model training as well, excepting two changes: a higher training batch size, which we find greatly improves the training time while not affecting the model's performance, and a higher number of transforms to increase the width of our network due to our larger library of simulated galaxies. The configuration of NSF hyperparameters used to train our model is given in Table \ref{tab:nsf_hyperparams}.

\begin{table}
    \centering
    \begin{tabular}{c|c}
        NSF Parameter & Value \\ \hline
        \texttt{model} & NSF\\
        \texttt{hidden features} & 64\\
        \texttt{num transforms} & 14\\
        \texttt{learning rate} & 0.0007\\
        \texttt{optimizer choice} & Adam\\
        \texttt{training batch size} & 512\\
        \texttt{stop after epochs} & 57\\
        \texttt{clip max norm} & 6.6566
    \end{tabular}
    \caption{Chosen hyperparameters for training our SBI model with the NSF neural density estimator. Our choices match those of TH26's hyperparameter optimization, excepting a higher training batch size and number of transforms.}
    \label{tab:nsf_hyperparams}
\end{table}

\begin{table}
    \centering
    \begin{tabular}{c|c}
       Model parameter  & $R^2$\\ \hline
       $\log(M_{\star} / M_{\odot})$  & 0.93\\
       $\log(Z/Z_{\odot})$  & 0.34\\
       $A_V$ [AB mag]  & 0.50\\
       $\log$(SFR/$M_{\odot}$ yr$^{-1}$) & 0.82\\
       $t_{25}$ & 0.01\\
       $t_{50}$ & 0.05\\
       $t_{75}$ & 0.06\\
       $\log$(SFR$_{10}$/$M_{\odot}$ yr$^{-1}$) & 0.84\\
       $\log$(SFR$_{100}$/$M_{\odot}$ yr$^{-1}$) & 0.87\\
       $\log(t_{\rm MW} / \textup{Myr})$  & 0.84\\
    \end{tabular}
    \caption{$R^2$ metrics for the inferred posterior median against the true values for the model validation for all eleven inferred model parameters, six of which are also shown in Figure \ref{fig:model_performance}.}
    \label{tab:R2}
\end{table}

\begin{figure*}
    \centering
    \includegraphics[width=1\linewidth]{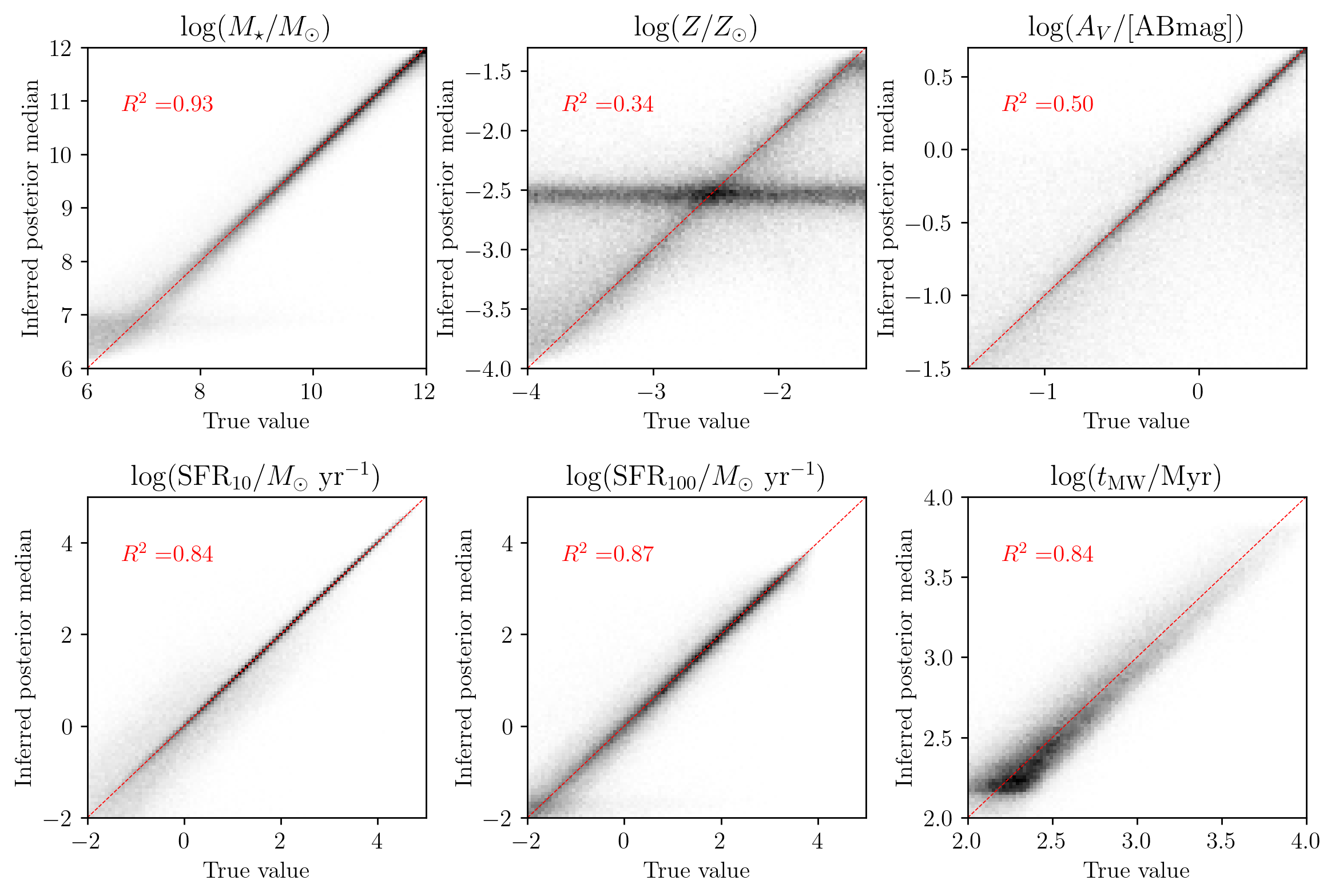}
    \caption{Training results for our SBI model: for six key parameters [stellar mass $\log(M_\star / M_\odot)$, metallicity $\log(Z/Z_{\odot})$, dust attenuation $\log(A_V / [\textup{AB mag}])$, SFR$_{10}$, SFR$_{100}$, and mass-weighted age $\log(t_{\rm MW} / \textup{Myr})$)], the median of the posterior inferred during training is plotted against the ``true'' value from the validation dataset from the model library for each parameter as 2D density maps. The red dashed line shows where the inferred value matches the true value, and the $R^2$ value from Table \ref{tab:R2} for each parameter is printed in each corresponding panel. The model infers dust attenuation on a linear scale, but in this figure $A_V$ is shown on a log scale. The axis limits do not reflect the prior edges from Table \ref{tab:priors}, but are instead chosen to show the areas of the density maps containing the majority of the data.}
    \label{fig:model_performance}
\end{figure*}

The model took $\sim$3 days to train, doing so over 495 epochs with a best validation loss of -15.3. The model trained on 90\% of the simulated data while 10\% was withheld for validation. For six key inferred parameters in our model (stellar mass, metallicity, dust attenuation, SFR$_{10}$, SFR$_{100}$, and mass-weighted age), we show the true (simulated) value from the validation dataset against the median of the model's inferred posterior distribution in Figure \ref{fig:model_performance}, along with the $R^2$ values for each parameter. The $R^2$ metric, or the coefficient of determination, is given by the proportion of variance in the dependent variable (the inferred parameter) that is predictable from the independent variable (the true parameter). $R^2$ can be written as

\begin{equation}
    \label{eq:R2_metric}
    R^2 = 1 - \frac{\sum_i (x_{\textup{true}, i} - x_{\textup{predict}, i})^2}{\sum_i (x_{\textup{true}, i} - \bar{x}_{\textup{true}})^2},
\end{equation}
where, for a given SED parameter $x$, $x_{\textup{true}, i}$ is the $i$th true parameter from the training dataset, $\bar{x}_{\textup{true}}$ is the mean over all true parameters in the training dataset, $x_{\textup{predict}, i}$ is the $i$th value predicted by the model during training, and $i$ sums over all galaxies in the training data. Higher values of $R^2$ closer to 1 are desirable in most cases.

The $R^2$ values for all inferred parameters from the posterior median of the model's guess for each simulated galaxy of the validation data are given in Table \ref{tab:R2}. We choose to report $R^2$ values for the posterior medians instead of all posterior draws because the latter can lead to deceptively high values for parameters (e.g. metallicity) that have wide and unconstrained posterior distributions. 

The Dense Basis SFH parameters (recent SFR and quantile times) are excluded from Figure \ref{fig:model_performance}. SFR is excluded because its inferred vs true values are almost identical to those of SFR$_{10}$ and SFR$_{100}$, and we choose to use the timescale-averaged SFRs over the Dense Basis instantaneous SFR in our analysis. The quantile times ($t_{25}$, $t_{50}$, $t_{75}$) are excluded from Figure \ref{fig:model_performance} and our analysis because, as previously mentioned, they are highly degenerate with each other and cannot be inferred accurately by our model. 

\begin{figure}
    \centering
    \includegraphics[width=1\linewidth]{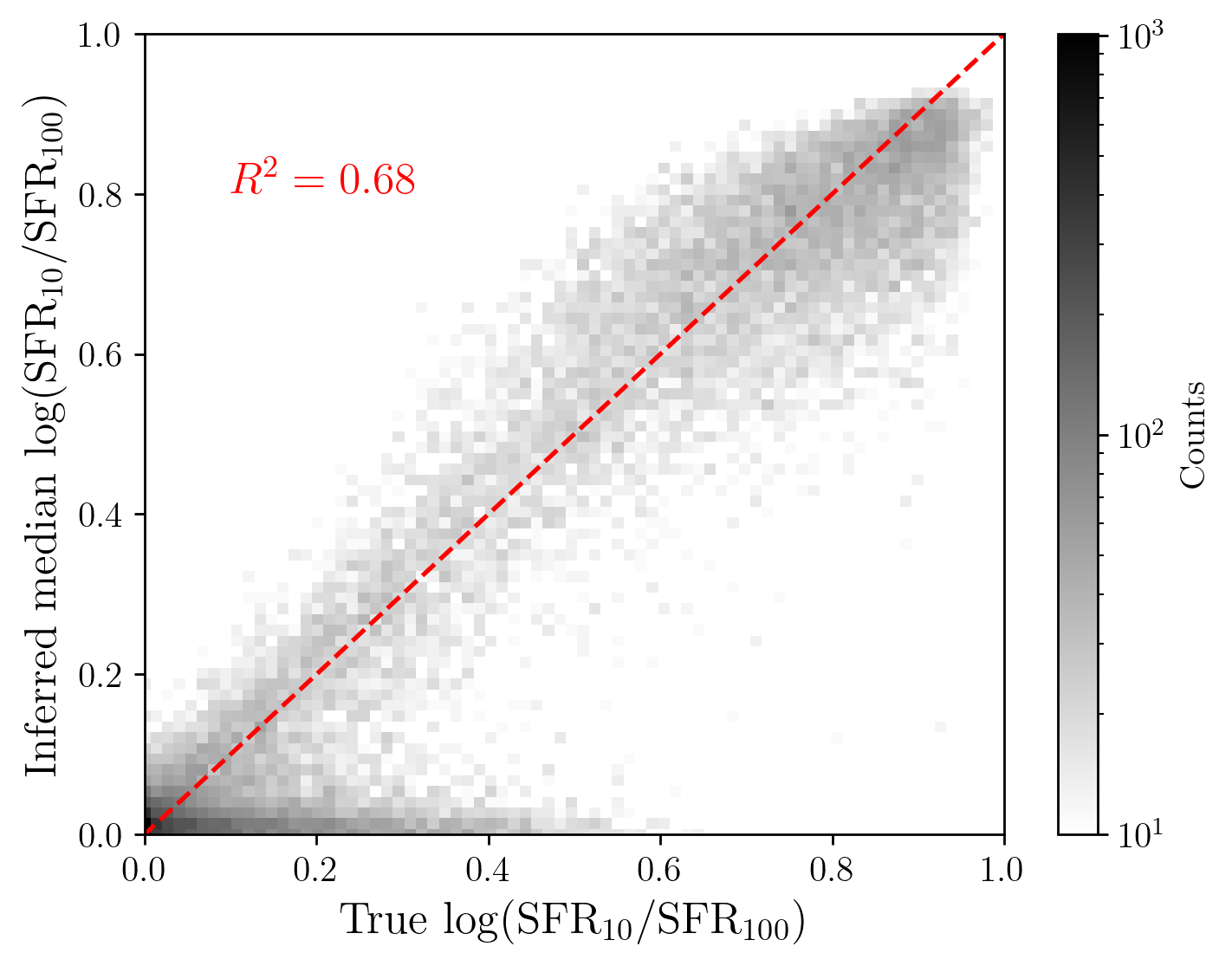}
    \caption{For each posterior draw for SFR$_{10}$ and SFR$_{100}$ (shown in \ref{fig:model_performance}) used during model validation, we take the logarithm of the burstiness ratio SFR$_{10}$/SFR$_{100}$ and show the median of the distribution against the true value of logarithmic burstiness for simulated SEDs that have a true burstiness ratio $>1$. The layout follows that of the panels in Figure \ref{fig:model_performance}, except the density map here is given in logarithmic counts, due to the abundance of simulated galaxies with a burstiness ratio of $\sim 1$.}
    \label{fig:burst_performance}
\end{figure}

From Table \ref{tab:R2} and Figure \ref{fig:model_performance}, we see the model successfully recovers the posterior medians for stellar mass, the SFR timescale averages, and mass-weighted age, as all of these parameters have $R^2 > 0.80$ between the inferred median and the true value. The model performs well with inferring dust attenuation, but with significant scatter. The lack of accuracy in recovering metallicity is likely due to the photometric dust-metallicity degeneracy, as well as our restrictive assumptions on the dust and emission models. Even though the model struggled with inferring quantile times and metallicity, we do not rely on these parameters for the scientific analysis performed in this work. Therefore, Figure \ref{fig:model_performance} shows our SBI model is suitable for the purposes of measuring star formation and SFH burstiness (derived from SFR$_{10}$ and SFR$_{100}$). From the posterior draws of SFR$_{10}$ and SFR$_{100}$, we computed the model's inferred measure of burstiness compared with that of the true burstiness in Figure \ref{fig:burst_performance}. For the simulated galaxies in the validation set with a true SFR$_{10}$/SFR$_{100} > 1$, the median of the inferred posterior distribution for burstiness compared with the true burstiness gives $R^2 = 0.68$.

Additional machine learning metrics for the model that are output by \texttt{synference} for the SBI model are given in Appendix \ref{app:ML_metrics}, which provide additional information on the biases and coverage of the model.

\subsection{Object Selection}
\label{subsec:selection}

From the catalogs in Section \ref{sec:data}, we apply our SBI model to galaxies that have a SNR greater than 5 in the F444W filter with the KRON aperture and have coverage in at least 10 filters among the NIRCam bands. We exclude little red dots (LRDs) and active galactic nuclei (AGN) from our galaxy sample by cross-matching with the photometrically-selected LRDs in \cite{rinaldi_LRDs2026} and spectroscopically-confirmed Type-I and Type-II AGN from \cite{juodzbalis_AGN2026} and \cite{scholtz_AGN2025}. Additionally, we require that these galaxies have photometric redshifts in our prior range of $0.1 < z < 14$, as some objects in the catalog have photometric redshifts $>14$. This leaves us with an SED-fitting catalog of $\sim$110,000 objects in the GOODS-S field to which we apply our SBI model. 

During inference, the SBI model rejects any posterior samples that lie outside the distribution of the parameter priors given in Table \ref{tab:priors}. For a given object, inference takes much less than 1 second, but if less than 500 posterior samples are accepted for a galaxy after 10 seconds, the galaxy is considered ``out of distribution'' and the model moves on to the next galaxy. In most cases, this is due to no posterior samples being accepted for a given galaxy. This results in $\sim$3,800 galaxies ($\sim$3.4\% of input catalog) without inferred parameters from the model, leaving us with $\sim$105,000 galaxies for analysis.  The $\sim$3,800 galaxies without parameters are primarily low signal-to-noise detections, with 80\% having an average SNR less than 1, and 93\% having an average SNR of less than 5 (galaxies are selected based on SNR in F444W only, as to not restrict our redshift range, but are allowed to have lower SNR in other filters).

\subsection{Measuring the Density Field}
\label{subsec:KDE}

\begin{figure*}
    \centering
    \includegraphics[width=1\linewidth]{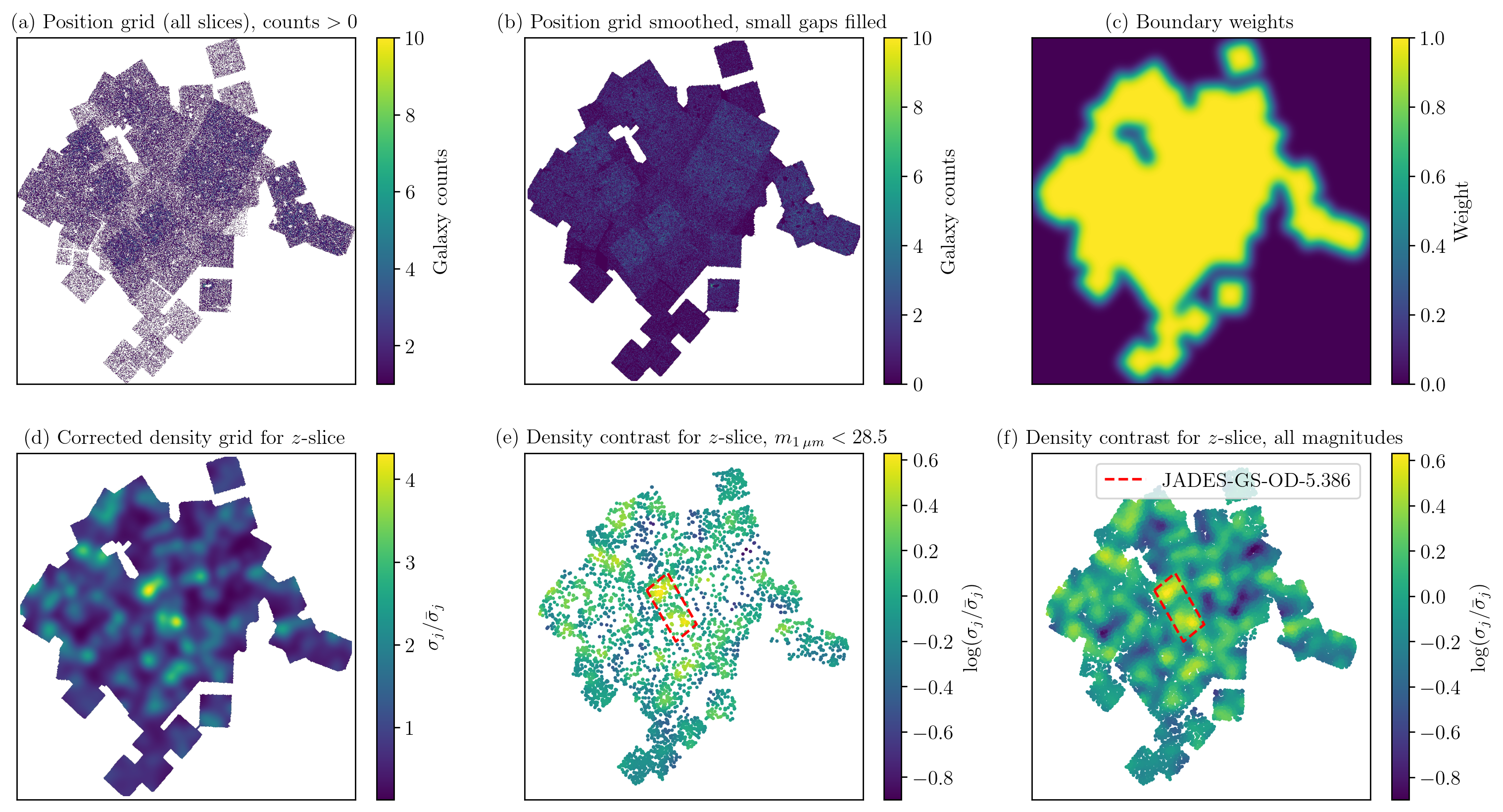}
    \caption{Summary of the Gaussian KDE procedure. Panels (a) and (b) show the spatial distribution of galaxies across all $z$-slices, while panels (c)-(f) show that of galaxies in a single $z$-slice ($5.372 < z < 5.444$) chosen to show the spectroscopically confirmed overdensity JADES-GS-OD-5.386. For this figure, panels (c)-(f) are shown for the randomly selected slice. \textbf{(a)}: Galaxies in the GOODS-S field with at least 3 NIRCam detections are histogrammed into a $800\times800$ pixel grid using their flat-field coordinate positions derived from their R.A. and Dec. coordinates (see Equations \ref{eq:x} and \ref{eq:y}). A binary mask is applied to exclude pixels with no galaxy counts. \textbf{(b)}: The binary mask is smoothed and small holes within the survey boundaries are closed. \textbf{(c)}: Boundary weights are calculated based on the fraction of the Gaussian kernel lying outside the binary (``footprint'') mask. Yellow pixels have a weight of 1 while purple pixels have a weight of 0. \textbf{(d)}: The weighted Gaussian KDE grid for the $z$-slice, using its optimized bandwidth and corrected for boundaries using the boundary weights. Only the counts of galaxies with $m_{1 \: \mu \rm m} < 28.5$ mag in the slice are used in KDE. \textbf{(e)}: Spatial positions of galaxies in the $z$-slice with with $m_{1 \: \mu \rm m} < 28.5$, colored by their density contrast $\log(\sigma_j(\mathbf{X}_i) / \bar{\sigma}_j)$. \textbf{(f)}: Spatial positions of all galaxies in the $z$-slice regardless of magnitude, colored by their density contrast $\log(\sigma_j(\mathbf{X}_i) / \bar{\sigma}_j)$. In panels (e) and (f), a red, dotted region is drawn around the coordinates of GS-OD-5.386 as reported in \cite{jakob_ovd2024}.}
    \label{fig:ovd}
\end{figure*}

\begin{figure}
    \centering
    \includegraphics[width=1\linewidth]{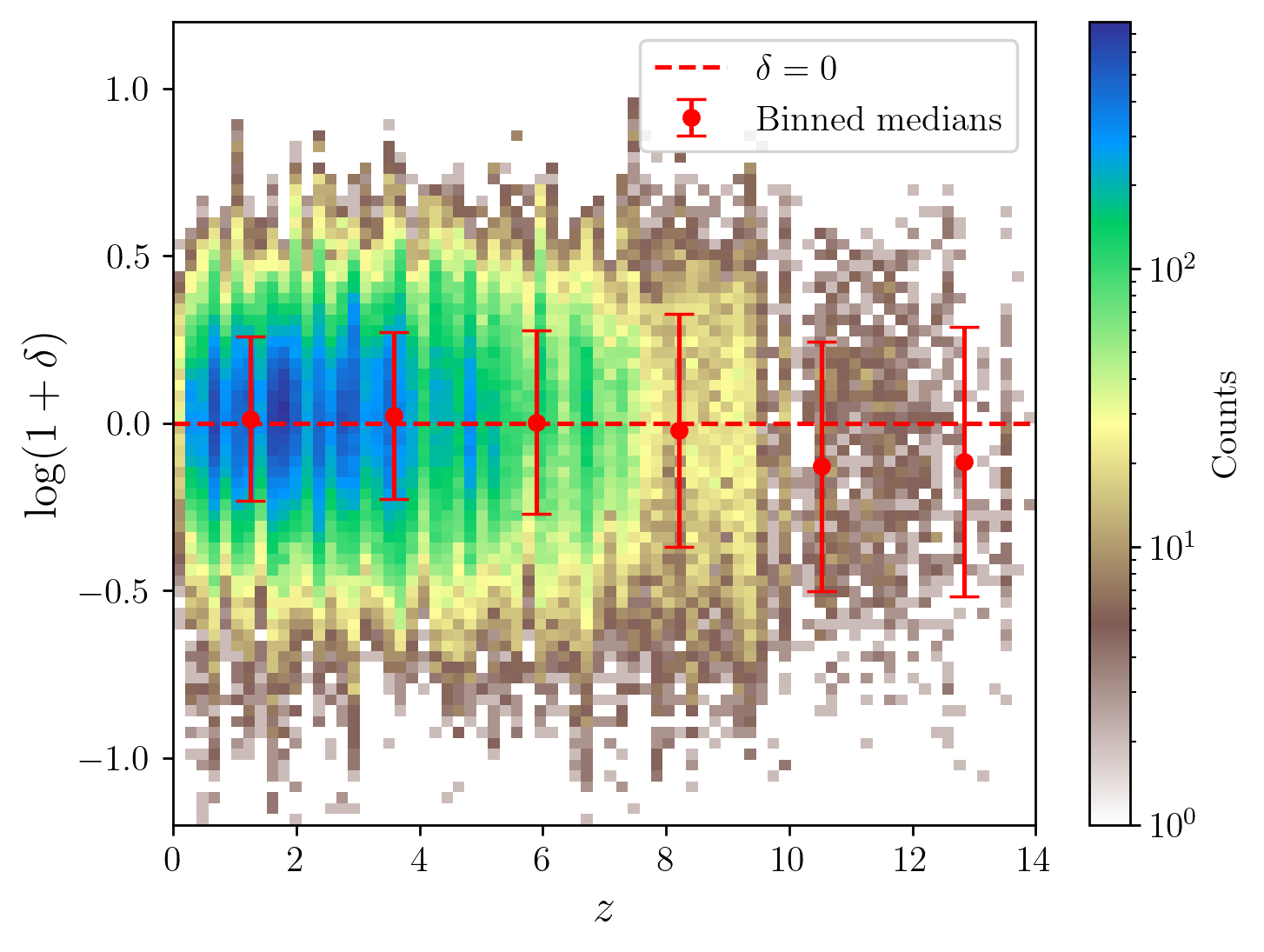}
    \caption{The distribution of logarithmic density contrast $\log(1 + \delta)$ as a function of redshift $z$ for all galaxies in the photometric catalog described in Section \ref{sec:data} with at least 3 NIRCam detections. $\delta$ is defined by Equations \ref{eq:von_mises_kernel}-\ref{eq:final_delta}. Density map is given in logarithmic counts. $\delta = 0$, where density contrast is equal to the average across a given $z$-slice, is marked by the dotted, red line. To show that the average overdensity across redshift is consistent with $\delta = 0$, the median $\log(1 + \delta)$ values in 6 evenly spaced bins of redshift are plotted in red, with the error bars denoting the standard deviation in those bins.}
    \label{fig:ovd_vs_z}
\end{figure}

To measure the density contrast $\delta$ across the GOODS-S field, we use a procedure similar to those of \cite{CANDELS_env2020}, \cite{yongda_densities_2025}, and \cite{COSMOS_env_2026}, which all utilize weighted kernel density estimation (wKDE) with boundary correction. 

We first split the GOODS-S field into equal co-moving radial bins (``$z$-slices'') of 35 Mpc $h^{-1}$, chosen to follow the physical arguments given by \cite{CANDELS_env2020} (see their Section 3.1). This divides our redshift range of $0.1 < z < 14$ into 283 slices of equal comoving width, each of which can be approximated as a 2D surface. Then, based on each galaxies photometric redshift PDF approximated by a Gaussian distribution with a mean of $z_{\rm peak}$ and a standard deviation of $(z_{84} - z_{16}) / 2$ (see Section \ref{subsec:redshifts}), we calculate the ``weight'' of each galaxy $i$ in each $z$-slice $j$ ($w_{ij}$) by the fraction of the PDF that is in a given $z$-slice. The Gaussian approximation for photometric redshifts follows the procedures of \cite{yongda_densities_2025} and \cite{COSMOS_env_2026}. These weights will be used in the Gaussian KDE procedure to account for the uncertainties in the photometric redshifts. Before KDE is performed, the galaxy coordinates $(\textup{R.A.}_i, \textup{Dec.}_i)$ from the photometric catalog described in Section \ref{subsec:photometry} are converted to small-field projected coordinates ($x_i$, $y_i$) via 

\begin{equation}
    \label{eq:x}
    x_i = (\textup{R.A.}_i - \langle\textup{R.A.}\rangle)\cos(\langle{\textup{Dec.}}\rangle)
\end{equation}
and
\begin{equation}
    \label{eq:y}
    y_i = \textup{Dec.}_i - \langle\textup{Dec.}\rangle,
\end{equation}
where $\langle\textup{R.A.}\rangle$ and $\langle\textup{Dec.}\rangle$ are the median R.A. and Declination coordinates of the field.

We choose the 2D Gaussian kernel, whose kernel function $K$ is given by

\begin{equation}
    \label{eq:von_mises_kernel}
    K(\mathbf{X}_i; \mathbf{X}_0) = \frac{1}{2\pi b^2}\exp \left(-\frac{|\mathbf{X}_i - \mathbf{X}_0|^2}{2b^2} \right),
\end{equation}
where $\mathbf{X}_i = (x_i, y_i)$ are the coordinates of all galaxies in the given $z$-slice, $\mathbf{X}_0 = (x_0, y_0)$ is the position where the kernel is evaluated at, and $b$ is the angular bandwidth, discussed in the next paragraph. The surface number density $\sigma$ in $z$-slice $j$ evaluated at position $\mathbf{X}_0$ is 

\begin{equation}
    \label{eq:vm_KDE}
    \sigma_j(\mathbf{X}_0) = \sum_i w_{ij} K(\mathbf{X}_i; \mathbf{X}_0),
\end{equation}
where the sum $i$ is over all galaxies with a weight of at least $w_{ij} > 0.01$ in the $j$-th $z$-slice.

Bandwidth selection is important to the accuracy of the KDE procedure, as bandwidths that are too small or too large can lead to undersmoothing (high variance) or oversmoothing (high bias). Additionally, the optimal global bandwidth used must be different for each $z$-slice, and is expected to increase with redshift due to decreasing angular source density at higher redshifts. For each redshift slice, we use likelihood cross-validation (LCV) to find the optimal global bandwidth $b$ by performing a grid search from 0.0001 to 0.01 degrees with 20 steps using \texttt{GridSearchCV} from the \texttt{scikit-learn} Python library \citep{scikit-learn}. 





To correct for the boundaries of the field, we use a footprint function that supplies a binary mask to each pixel on the coordinate grid, smoothed with the same Gaussian kernel used for the galaxy field. The fraction of the Gaussian kernel that lies outside the field is calculated using the binary mask, and the density field near the boundary is then re-normalized based on this fraction. 

For each $z$-slice with optimized bandwidth $b$, a smooth, 800$\times$800 grid is created based on the $(x_i, y_i)$ coordinates of the galaxies in the slice. The mean angular width of a pixel in this grid is 1.7'', corresponding to physical co-moving widths of 14 kpc, 12 kpc, and 7 kpc at redshifts 1, 4, and 10, respectively. The resolution of this grid is chosen such that the angular width of a pixel is roughly an order of magnitude less than the typical optimized angular bandwidth $b$. Then, using the \texttt{KernelDensity} from \texttt{scikit-learn}, a 800$\times$800 density grid (corrected with the boundary weights) is created and interpolated using the slice's galaxy positions. This gives a smooth, boundary-corrected estimate for the 2D galaxy surface number density $\sigma_j$ for any $z$-slice $j$. 


The number density of high-redshift and/or low-mass galaxies will be biased towards areas of the GOODS-S field with the deepest coverage (e.g. the JADES Origins Field). Therefore, the bias introduced by the varying depth across the GOODS-S field must be accounted for. We apply an approximate magnitude cut at 1 micron (rest-frame) of $m_{1 \: \mu m} < 28.5$ AB mag to account for this bias across the field, as this magnitude roughly corresponds to the DR5 5$\sigma$ detection limit. When this cut is applied, the average overdensity $\log(1 + \delta)$ does not decrease significantly across redshift, as shown in Figure \ref{fig:ovd_vs_z}. This is approximated by using the magnitude in the wide filter (F115W, F150W, F200W, F277W, F356W, or F444W) that is closest to 1 rest-frame micron using each galaxy's $z_{\rm peak}$. For galaxies with their 1 micron rest frame flux redshifted out of the wavelength range of these filters, we use the F444W filter for their $m_{1 \: \mu m}$. This magnitude cut is applied when creating the Gaussian KDE interpolator, but the interpolator is still applied to all galaxies in our fitting catalog (see Section \ref{subsec:selection}) regardless of magnitude. 

For this procedure, we include all galaxies with the magnitude cut and filter coverage in at least 3 NIRCam bands. We use less restrictive criteria for filter coverage than for our SED-fitting catalog selected in Section \ref{subsec:selection} in order to more accurately describe the underlying density field around the galaxies that are selected for inference. Figure \ref{fig:ovd} summarizes the KDE procedure in the following steps for $z$-slice $5.372 < z < 5.444$. This procedure is as follows:

\begin{enumerate}[label=(\alph*)]
    \item All $(x_i, y_i)$ positions across all $z$-slices are binned into a $800\times800$ pixel grid, to which a binary mask is applied where each pixel is required to have a non-zero galaxy count.
    \item To close small gaps within the boundaries, the mask is smoothed to where only pixels outside of the survey area are excluded by the binary mask. This is the final ``footprint mask'' used to calculate boundary weights for each $z$-slice.
    \item Boundary weights for a given $z$-slice are calculated using the fraction of the Gaussian kernel that lies outside the footprint mask, smoothed using the $z$-slice's optimal bandwidth $b$. The weights are numbers ranging from 0 to 1, and the density grid is considered ``corrected'' when the density values for each pixel are divided by this boundary weight.
    \item For all galaxies with weight $w_{ij} > 0.01$ and $m_{1 \: \mu \rm m} < 28.5$ in a given $z$-slice, weighted Gaussian KDE is performed on the same $800\times800$ pixel grid with the bandwidth $b$ optimized for that $z$-slice, which is then corrected for the boundaries of the field.
    \item The corrected density field is interpolated using the positions for all galaxies with $w_{ij} > 0.01$ and $m_{1 \: \mu \rm m} < 28.5$.
    \item The corrected density field is interpolated using all galaxy positions with $w_{ij} > 0.01$ in the given $z$-slice, regardless of magnitude, to determine $\sigma_j(\mathbf{X}_i)$ for each galaxy (see Equations \ref{eq:von_mises_kernel} and \ref{eq:vm_KDE}).
\end{enumerate}

The $z$-slice $5.372 < z < 5.444$ is chosen based on the spectroscopically confirmed overdensity in GOODS-S previously discovered by \cite{jakob_ovd2024}, dubbed JADES-GS-OD-5.386. There are many other spectroscopic and photometric overdensities in the GOODS-S field at different redshifts previously reported by other studies, e.g. \cite{jakob_ovd2024, jakob_ovd_z5.4, shah2024, wu_ovd2026}. As shown by Figure \ref{fig:ovd}, the KDE procedure successfully reproduces the overdensity centered around the coordinates of JADES-GS-OD-5.386 (red, dotted square in bottom center and bottom right panels). 

After this procedure is applied for each of the 283 $z$-slices, the smooth corrected density grid is used to calculate a mean density $\bar{\sigma}_j$ for the slice, and we define the final density contrast $\delta$ for galaxy $i$ as


\begin{equation}
    \label{eq:final_delta}
    \delta_i = \frac{\sigma_j(\mathbf{X}_i)}{\bar{\sigma}_j} - 1,
\end{equation}
where $j$ is taken to be the $z$-slice in which galaxy $i$'s $z_{\rm peak}$ lies, and $\bar{\sigma}_j$ is the mean surface density for that $z$-slice.

The logarithmic density contrast $\log(1 + \delta)$ as a function of redshift for each galaxy with 3 or more NIRCam detections in the GOODS-S field is shown in Figure \ref{fig:ovd_vs_z}. This figure demonstrates that our measure of density contrast, on average, does not increase or decrease greatly with redshift. Because $\delta$ is a density relative with respect to the mean in the $z$-slice, we expect $\sim$50\% of galaxies in a given slice to be in overdense regions while the other $\sim$50\% are considered to be in underdense regions in a given $z$-slice.

\begin{figure*}
    \centering
    \includegraphics[width=1\linewidth]{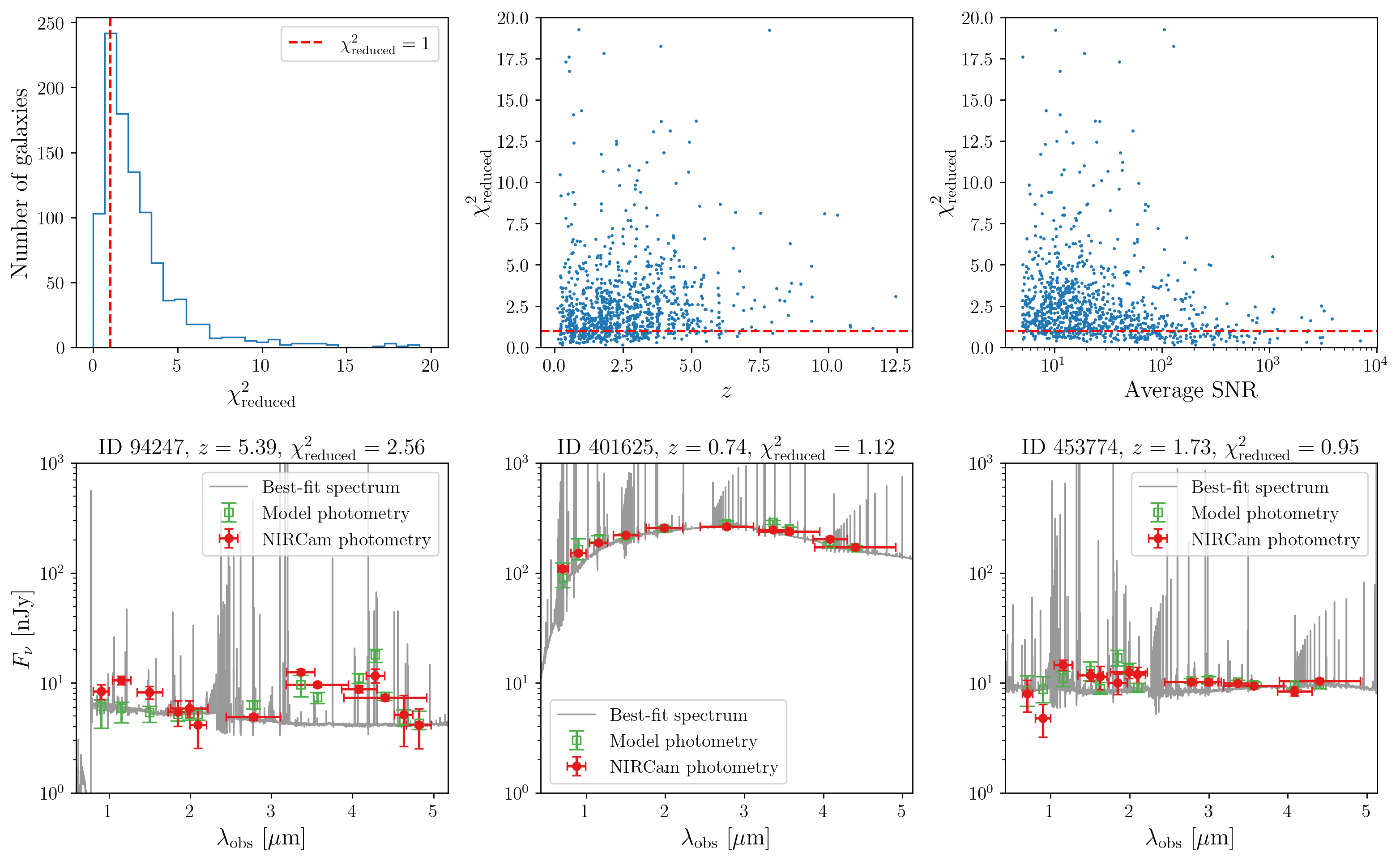}
    \caption{For 1,000 randomly chosen galaxies from our inference catalog (\ref{subsec:selection}), we use the full inferred parameter posteriors from \texttt{synference} to model the photometry in each observed filter via \texttt{synthesizer} using the same simulator used to create the model library. We compute a per-filter (``reduced'') $\chi^2$ metric between the observed and predicted photometry in nJy. \textbf{Top row:} Distribution of per-filter $\chi^2$ for all 1,000 galaxies (left). Per-filter $\chi^2$ for these galaxies is given as a function of their redshift (middle) and as a function of their average SNR (right). In each panel, $\chi^2_{\rm reduced} = 1$ is represented by a horizontal or vertical red dotted line. \textbf{Bottom row:} For three galaxies randomly chosen from the subset of 1,000 galaxies with different redshifts and filter coverage, their Kron photometry from the catalog described in Section \ref{subsec:photometry} is plotted against their model photometry from \texttt{synference} and \texttt{synthesizer}, both given as nJy on a logarithmic scale, as a function of observed wavelength $\lambda_{\rm obs}$ in microns. The full SED from \texttt{synthesizer} is also shown, in gray. The observed photometry is given as red circles, while the PPC fluxes are given as clear, green squares. The red vertical errors represent the photometric errors from the catalog, while the red horizontal errors represent filter bandwidths. The green squares represent the 50th percentile value from the posterior distribution of the modeled flux, while the green errors represent the the difference between the 84th and 16th percentile values. The JADES DR5 ID, photometric redshift, and per-filter $\chi^2$ are given for each object at the top of each panel.} 
    \label{fig:PPC}
\end{figure*}

\section{Results}
\label{sec:results}

\subsection{SED Recovery}
\label{subsec:accuracy}

In Section \ref{subsec:SBI}, we showed our SBI model's performance in recovering the true parameter values from the simulated galaxy library constructed with \texttt{synthesizer}. In this section, we discuss the accuracy of our model when applied to real photometry in the GOODS-S field. 

It is important to note that the amortized inference allowed by SBI instantaneously recovers the 16th, 50th, and 84th percentile values of the posterior distribution of each model parameter, but not the full modeled SED itself. SED recovery is more time intensive, as it involves reconstructing a simulated galaxy based on the inferred parameters through \texttt{synthesizer}. First, the \texttt{synference} model infers parameters for a given set of photometry, then those parameters are used by \texttt{synthesizer} to recover the model SED.  

As a test of accuracy, we recover the broadband photometry of 1,000 randomly chosen galaxies from our inference catalog using the same simulator that created the model library. Comparing this modeled photometry to the observed NIRCam photometry tests whether or not the simulator used to generate the model library (see Section \ref{subsec:SBI}) can reproduce photometry similar to that of the observational catalog based on the model parameters inferred from the observed photometry. The chosen galaxies span the entire range of redshift and stellar mass. For each of these galaxies, we compute a reduced (per-filter) $\chi^2$ metric between the two sets of photometry. The distribution of this reduced $\chi^2$ metric, including as a function of redshift $z$ and average SNR, is shown in the top row of Figure \ref{fig:PPC}. Additionally, predicted vs observed fluxes for three example galaxies with different redshifts are shown in the bottom row of Figure \ref{fig:PPC}, along with the full SED modeled from \texttt{synthesizer}.

It should be noted that the model fluxes shown in Figure \ref{fig:PPC} are noiseless, and are given in linear flux units (nJy), when the model trains on and infers noisy photometry in units of asinh magnitudes (see Section \ref{subsec:SBI}). The median per-filter $\chi^2$ is 1.96. 97\% of the random galaxy sample has a per-filter $\chi^2 < 10$, 88\% have $\chi^2 < 5$, and 80\% have $\chi^2 < 3.75$. While the histogram in the top left panel in Figure \ref{fig:PPC} is centered at 1, there is a significant amount of outliers extending out to a reduced $\chi^2$ of $\sim$20. This is most likely due to the fact that modeling the full SED requires all parameters inferred by the model, including those that are not well-recovered (e.g. metallicity, SFH quantile times; see Table \ref{tab:R2}) and are therefore not used in our analysis. The lack of accurate recovery for some of these parameters may lead to a lack of accuracy in modeling the full SED. For an additional test, we compare the inferred parameters that are used in our analysis (stellar mass, SFR$_{10}$, SFR$_{100}$) to those obtained in the JADES DR5 Stellar Population Catalog \citep{QiaoCatalog2026} in Appendix \ref{app:qiao_comparison}.

\subsection{Stellar Mass}

\label{subsec:st_mass}
\begin{figure}
    \centering
    \includegraphics[width=1\linewidth]{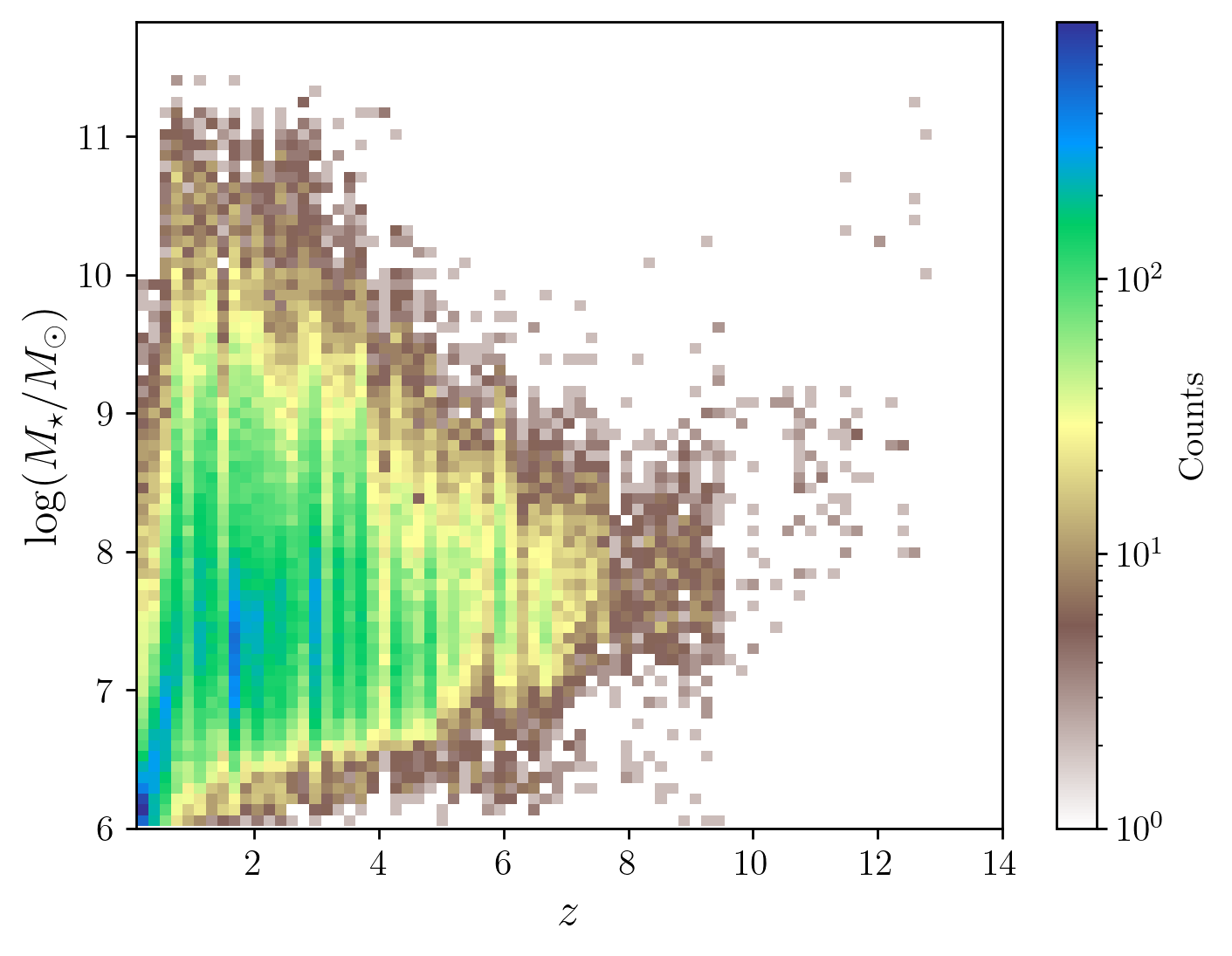}
    \caption{Stellar mass $\log(M_{\star}/M_{\odot})$ for each of the $\sim$105,000 galaxies in the inference catalog (50th percentile value from the inferred posterior) as a function of redshift $z$. Distribution is given by a density map with logarithmic counts.}
    \label{fig:st_mass_vs_z}
\end{figure}

\begin{figure}
    \centering
    \includegraphics[width=1\linewidth]{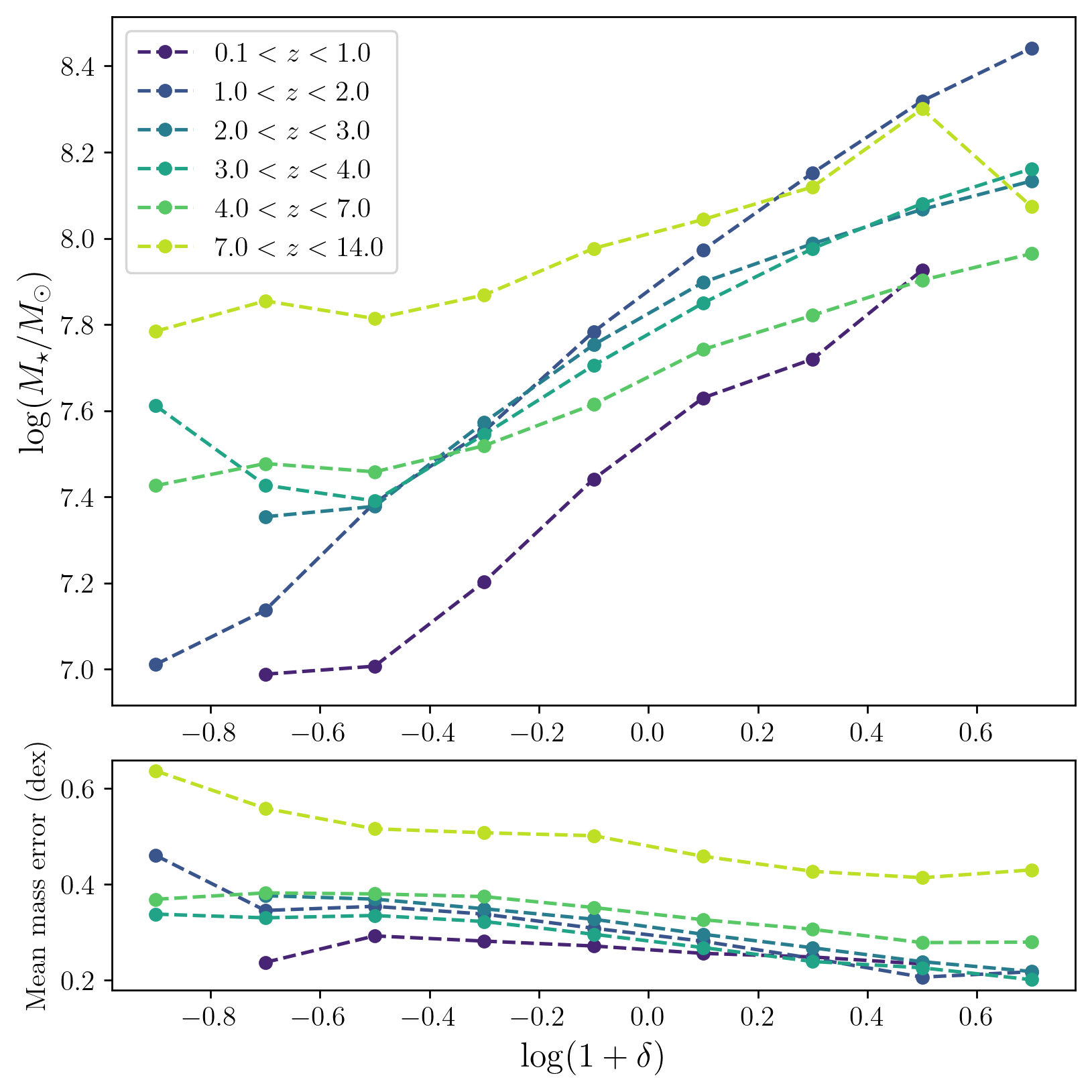}
    \caption{\textbf{Top:} For six bins of redshift, the median stellar mass $\log(M_{\star}/M_{\odot})$ from 10 bins of logarithmic density contrast $\log(1 + \delta)$ is shown against the bin median $\log(1 + \delta)$. The darker color lines correspond to lower $z$ while the lighter color lines correspond to higher $z$. \textbf{Bottom:} For each density contrast bin, with lines colored by the same redshift bins, we show the average error in inferred stellar mass, estimated by the difference between the 84th and 16th percentile masses inferred for each galaxy divided by 2.}
    \label{fig:st_mass_ovd}
\end{figure}

The distribution of the 50th percentile stellar mass from the posterior distribution inferred by \texttt{synference} for each galaxy in our inference catalog as a function of redshift is shown in Figure \ref{fig:st_mass_vs_z}. For galaxies at redshifts $z > 10$, roughly 13\% have stellar masses greater than $10^{10} M_{\odot}$, and should be considered as unphysical outliers. The majority of these outliers have low SNR detections, with 93\% having an average SNR less than 5, and 84\% having an average SNR of less than 2. 

\begin{table}
    \begin{tabular}{lrr}
    \centering
    \label{tab:st_mass_pearson}
    Redshift bin & Pearson $r$ & $p$-value \\
    \hline
    $0.1 < z < 1$ & $0.989$ & $10^{-5}$ \\
    $1 < z < 2$ & $0.998$ & $10^{-9}$ \\
    $2 < z < 3$ & $0.985$ & $10^{-5}$ \\
    $3 < z < 4$ & $0.912$ & $0.001$ \\
    $4 < z < 7$ & $0.977$ & $10^{-5}$ \\
    $7 < z < 14$ & $0.885$ & $0.001$ \\
    \hline
    \end{tabular}
    \caption{Pearson coefficients $r$ (middle column) and their associated $p$-values (righthand column) for each environmental trend shown in Figure \ref{fig:st_mass_ovd} (average stellar mass against logarithmic density contrast $\log(1 + \delta)$) organized by redshift bin (lefthand column).}
\end{table}

The average median stellar mass in 10 bins of $\log(1 + \delta)$ for 6 different bins of redshift is shown in Figure \ref{fig:st_mass_ovd}, with each trend colored by a redshift bin and each point representing the average mass in a $\log(1 + \delta)$ bin. From this distribution of stellar mass, we choose mass bins with edges $\log(M_{\star}/M_{\odot}) \in [6.0, 7.0, 7.5, 8.0, 9.0, 12.0]$ for subsequent sections of the analysis. This ensures a roughly equal number of galaxies in each mass bin. Previous analyses of JADES photometric data in the GOODS-S field across redshifts $3 < z < 9$ have found 90\% mass completeness limits in the range $7 < \log(M_{\star}/M_{\odot}) < 8$ \citep{simmonds_prospector2024, puskas2025_merger_rate}. The redshift bins chosen for Figure \ref{fig:st_mass_ovd} and used for the rest of this analysis have edges $z_{\rm peak} \in [0.1, 1, 2, 3, 4, 7, 14]$. 

For each environmental trend in this study, we utilize the Pearson coefficient test to quantify the strength of the trend. The Pearson coefficient will be denoted as $r$ and the $p$-value will be denoted as $p$. The $r$ and $p$ values for each environmental trend shown in Figure \ref{fig:st_mass_ovd} is reported in Table \ref{tab:st_mass_pearson}. 

Figure \ref{fig:st_mass_ovd} shows a positive correlation between density contrast and stellar mass at all redshifts, consistent with the findings of \cite{COSMOS_env_2026}. This trend is strongest in the  $z < 3$ redshift bins ($r \sim 0.99$ on average) and flattens slightly at higher ($z > 3$) redshift ($r \sim 0.92$ on average). 

\begin{figure*}
    \centering
    \includegraphics[width=1\linewidth]{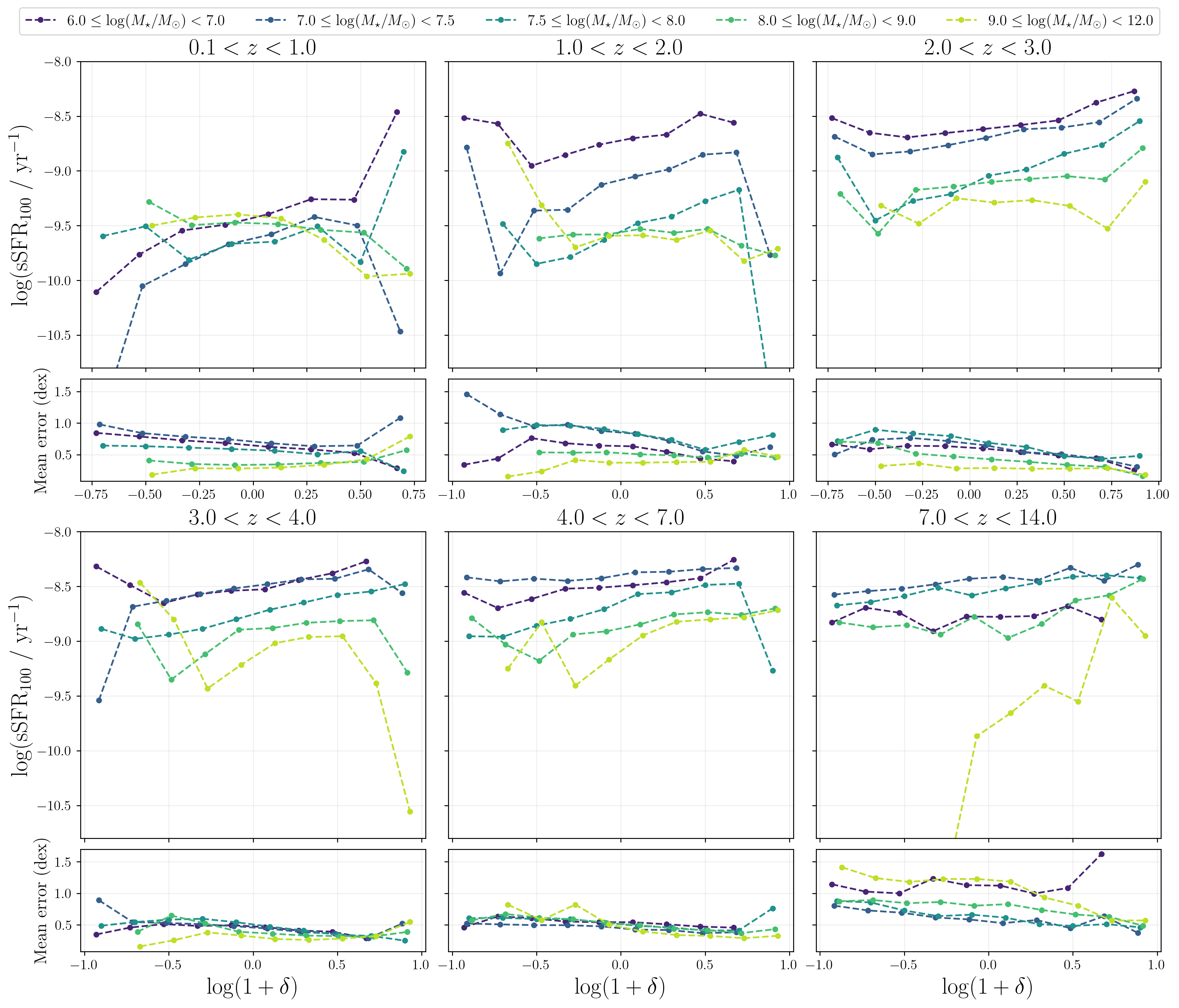}
    \caption{Specific star formation averaged over the last 100 Myr before observation [$\log$(sSFR$_{100}$/yr$^{-1}$)] derived from the stellar mass and SFR$_{100}$ inferred from \texttt{synference} against density contrast $\log(1 + \delta)$ at fixed redshift and stellar mass for all galaxies from the inference catalog (Section \ref{subsec:selection}). For each redshift bin, a larger panel (with the redshift range given at the top) shows the average specific star formation in each of the $\log(1 + \delta)$ bins, while the smaller subpanel shows the average error in sSFR$_{100}$ (derived from the 16th and 84th percentile values of the inferred $\log(M_{\star} / M_{\odot})$ and $\log$(SFR$_{100}/M_{\odot}$ yr$^{-1}$) for each galaxy). In all panels, each line represents a stellar mass bin within the redshift bin, colored by the key given at the top of the figure. }
    \label{fig:ssfr_ovd}
\end{figure*}

\subsection{Star Formation and Environment Across Redshift}
\label{subsec:sf_env}

\begin{table}
    \label{tab:pearson_ssfr}
    \centering
    \begin{tabular}{llrr}
    \hline
    Redshift bin & Stellar mass bin & Pearson $r$ & $p$-value \\
    \hline
    $0.1<z<1$ & $6\leq\log (M_\star/M_\odot)<7$ & $0.919$ & $0.001$ \\
    $0.1<z<1$ & $7\leq\log (M_\star/M_\odot)<7.5$ & $0.461$ & $0.25$ \\
    $0.1<z<1$ & $7.5\leq\log (M_\star/M_\odot)<8$ & $0.434$ & $0.283$ \\
    $0.1<z<1$ & $8\leq\log (M_\star/M_\odot)<9$ & $-0.858$ & $0.013$ \\
    $0.1<z<1$ & $9\leq\log (M_\star/M_\odot)<12$ & $-0.832$ & $0.020$ \\
    $1<z<2$ & $6\leq\log (M_\star/M_\odot)<7$ & $0.233$ & $0.546$ \\
    $1<z<2$ & $7\leq\log (M_\star/M_\odot)<7.5$ & $0.122$ & $0.737$ \\
    $1<z<2$ & $7.5\leq\log (M_\star/M_\odot)<8$ & $-0.270$ & $0.482$ \\
    $1<z<2$ & $8\leq\log (M_\star/M_\odot)<9$ & $-0.517$ & $0.189$ \\
    $1<z<2$ & $9\leq\log (M_\star/M_\odot)<12$ & $-0.727$ & $0.026$ \\
    $2<z<3$ & $6\leq\log (M_\star/M_\odot)<7$ & $0.716$ & $0.030$ \\
    $2<z<3$ & $7\leq\log (M_\star/M_\odot)<7.5$ & $0.836$ & $0.005$ \\
    $2<z<3$ & $7.5\leq\log (M_\star/M_\odot)<8$ & $0.729$ & $0.026$ \\
    $2<z<3$ & $8\leq\log (M_\star/M_\odot)<9$ & $0.777$ & $0.014$ \\
    $2<z<3$ & $9\leq\log (M_\star/M_\odot)<12$ & $0.239$ & $0.569$ \\
    $3<z<4$ & $6\leq\log (M_\star/M_\odot)<7$ & $0.357$ & $0.345$ \\
    $3<z<4$ & $7\leq\log (M_\star/M_\odot)<7.5$ & $0.685$ & $0.029$ \\
    $3<z<4$ & $7.5\leq\log (M_\star/M_\odot)<8$ & $0.961$ & $10^{-5}$ \\
    $3<z<4$ & $8\leq\log (M_\star/M_\odot)<9$ & $0.112$ & $0.775$ \\
    $3<z<4$ & $9\leq\log (M_\star/M_\odot)<12$ & $-0.690$ & $0.040$ \\
    $4<z<7$ & $6\leq\log (M_\star/M_\odot)<7$ & $0.870$ & $0.002$ \\
    $4<z<7$ & $7\leq\log (M_\star/M_\odot)<7.5$ & $0.869$ & $0.002$ \\
    $4<z<7$ & $7.5\leq\log (M_\star/M_\odot)<8$ & $0.239$ & $0.506$ \\
    $4<z<7$ & $8\leq\log (M_\star/M_\odot)<9$ & $0.668$ & $0.035$ \\
    $4<z<7$ & $9\leq\log (M_\star/M_\odot)<12$ & $0.714$ & $0.031$ \\
    $7<z<14$ & $6\leq\log (M_\star/M_\odot)<7$ & $0.149$ & $0.701$ \\
    $7<z<14$ & $7\leq\log (M_\star/M_\odot)<7.5$ & $0.882$ & $0.001$ \\
    $7<z<14$ & $7.5\leq\log (M_\star/M_\odot)<8$ & $0.946$ & $10^{-5}$ \\
    $7<z<14$ & $8\leq\log (M_\star/M_\odot)<9$ & $0.731$ & $0.016$ \\
    $7<z<14$ & $9\leq\log (M_\star/M_\odot)<12$ & $0.923$ & $10^{-4}$ \\
    \hline
    \end{tabular}
    \caption{Pearson coefficients $r$ and their corresponding $p$-values for each environmental trend shown in Figure \ref{fig:ssfr_ovd} (average specific SFR$_{100}$ against logarithmic density contrast $\log(1 + \delta)$). Each trend is specified by a stellar mass bin (second-to-left column) within a redshift bin (leftmost column).}
\end{table}

Figure \ref{fig:ssfr_ovd} shows the specific star formation averaged over the last 100 Myr before observation (sSFR$_{100}$), derived from the stellar mass and SFR$_{100}$ inferred from \texttt{synference} against density contrast $\log(1 + \delta)$ derived in Section \ref{subsec:KDE}. Each panel shows a redshift bin, while each line shows a different stellar mass bin within a redshift bin. Specific star formation is reported as the median of 10 bins in $\log(1 + \delta)$ in the larger panels, with each corresponding subpanel showing the average error in sSFR, derived from the 16th and 84th percentile values from the inferred posterior distributions of stellar mass and SFR$_{100}$. The results of the Pearson correlation test (Pearson coefficient $r$ and $p$-value) of each trend shown in Figure \ref{fig:ssfr_ovd} is reported in Table \ref{tab:pearson_ssfr}. 

Specific star formation, on average, increases with redshift at all masses. Environmental quenching is only apparent for the highest two mass bins ($M_{\star} > 10^8 M_\odot$) in the lowest two redshift bins ($z < 2$) and the highest mass bin ($M_{\star} > 10^9$) in the $3 < z < 4$ redshift bin, all of which have $r < 0$ (negative correlation) from Table \ref{tab:pearson_ssfr}. At all higher redshifts, the trends become either flat or positive, with no evidence for significant environmental quenching trends. The most apparent positive trends between sSFR$_{100}$ and $\log(1 + \delta)$ ($r \gtrsim 0.9$) occur at $M_{\star} > 10^7$ for the $7 < z < 14$ redshift bin, $M_{\star} < 7.5$ for the $3 < z < 7$ redshift bins, and $M_{\star} < 10^7$ for $z < 1$.

\begin{figure*}
    \centering
    \includegraphics[width=1\linewidth]{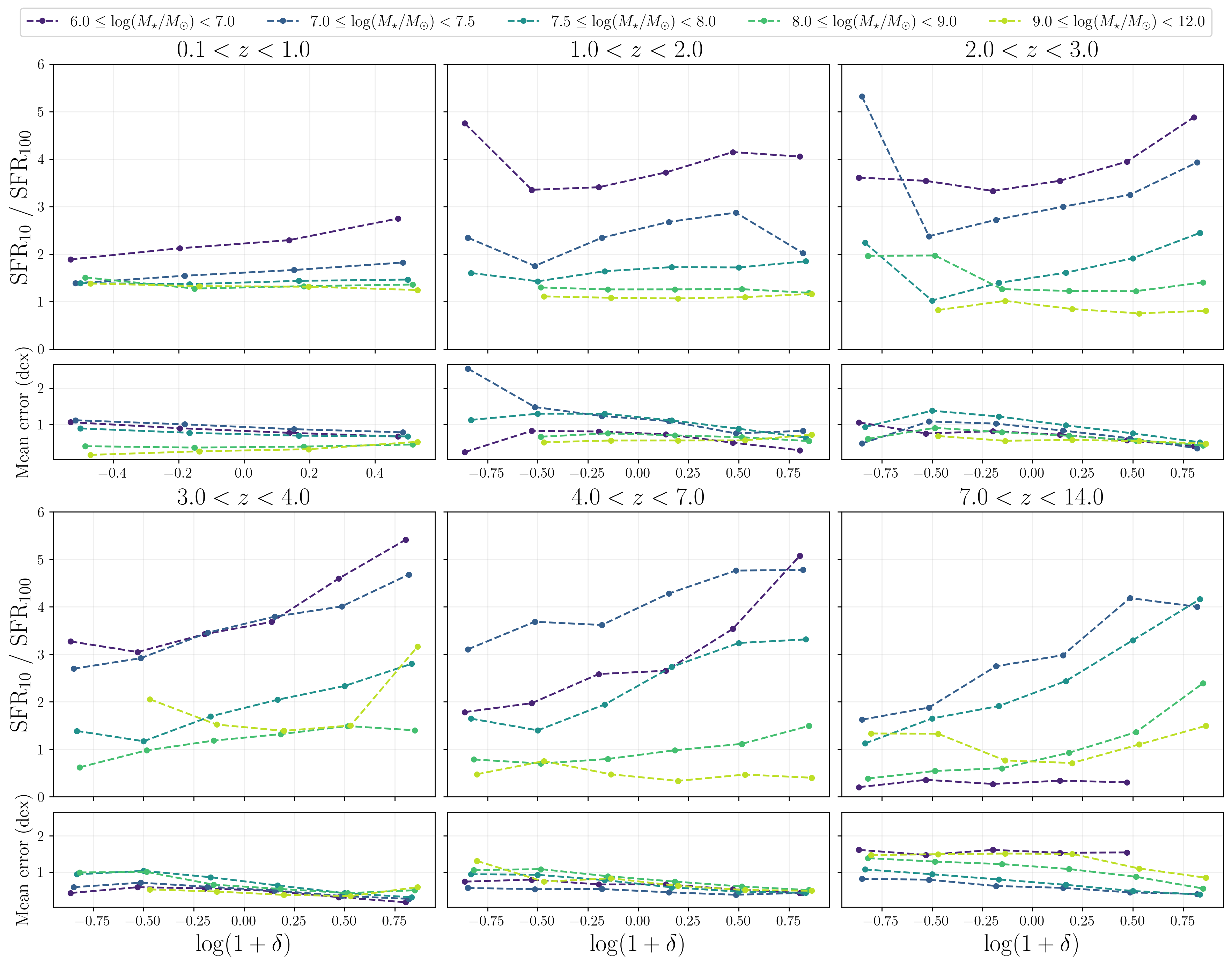}
    \caption{Burstiness ratio SFR$_{10}$/SFR$_{100}$, derived from the star formation rates averaged over 10 Myr and 100 Myr inferred from \texttt{synference}, against density contrast $\log(1 + \delta)$ at fixed redshift and stellar mass for all galaxies from the inference catalog (Section \ref{subsec:selection}). For each redshift bin, a larger panel (with the redshift range given at the top) shows the geometric mean in bins of $\log(1 + \delta)$, while the smaller subpanel shows the average error in $\log$(SFR$_{10}$/SFR$_{100}$) (derived from the 16th and 84th percentile values of the inferred $\log$(SFR$_{10}/M_{\odot}$ yr$^{-1}$)  and $\log$(SFR$_{100}/M_{\odot}$ yr$^{-1}$) for each galaxy). In all panels, each line represents a stellar mass bin within the redshift bin, colored by the key given at the top of the figure.}
    \label{fig:burst_ovd}
\end{figure*}

\subsection{Burstiness and Environment Across Redshift}
\label{subsec:burst_env}

\begin{table}
    \label{tab:pearson_burst}
    \centering
    \begin{tabular}{llrr}
    \hline
    Redshift bin & Stellar mass bin & Pearson $r$ & $p$-value \\
    \hline
    $0.1<z<1$ & $6\leq\log (M_\star/M_\odot)<7$ & $0.976$ & $0.024$ \\
    $0.1<z<1$ & $7\leq\log (M_\star/M_\odot)<7.5$ & $0.999$ & $0.001$ \\
    $0.1<z<1$ & $7.5\leq\log (M_\star/M_\odot)<8$ & $0.869$ & $0.131$ \\
    $0.1<z<1$ & $8\leq\log (M_\star/M_\odot)<9$ & $-0.508$ & $0.492$ \\
    $0.1<z<1$ & $9\leq\log (M_\star/M_\odot)<12$ & $-0.970$ & $0.030$ \\
    $1<z<2$ & $6\leq\log (M_\star/M_\odot)<7$ & $-0.082$ & $0.878$ \\
    $1<z<2$ & $7\leq\log (M_\star/M_\odot)<7.5$ & $0.272$ & $0.602$ \\
    $1<z<2$ & $7.5\leq\log (M_\star/M_\odot)<8$ & $0.822$ & $0.045$ \\
    $1<z<2$ & $8\leq\log (M_\star/M_\odot)<9$ & $-0.847$ & $0.070$ \\
    $1<z<2$ & $9\leq\log (M_\star/M_\odot)<12$ & $0.509$ & $0.381$ \\
    $2<z<3$ & $6\leq\log (M_\star/M_\odot)<7$ & $0.740$ & $0.093$ \\
    $2<z<3$ & $7\leq\log (M_\star/M_\odot)<7.5$ & $-0.204$ & $0.699$ \\
    $2<z<3$ & $7.5\leq\log (M_\star/M_\odot)<8$ & $0.394$ & $0.440$ \\
    $2<z<3$ & $8\leq\log (M_\star/M_\odot)<9$ & $-0.750$ & $0.086$ \\
    $2<z<3$ & $9\leq\log (M_\star/M_\odot)<12$ & $-0.463$ & $0.433$ \\
    $3<z<4$ & $6\leq\log (M_\star/M_\odot)<7$ & $0.914$ & $0.011$ \\
    $3<z<4$ & $7\leq\log (M_\star/M_\odot)<7.5$ & $0.989$ & $10^{-4}$ \\
    $3<z<4$ & $7.5\leq\log (M_\star/M_\odot)<8$ & $0.956$ & $0.003$ \\
    $3<z<4$ & $8\leq\log (M_\star/M_\odot)<9$ & $0.926$ & $0.008$ \\
    $3<z<4$ & $9\leq\log (M_\star/M_\odot)<12$ & $0.471$ & $0.424$ \\
    $4<z<7$ & $6\leq\log (M_\star/M_\odot)<7$ & $0.933$ & $0.007$ \\
    $4<z<7$ & $7\leq\log (M_\star/M_\odot)<7.5$ & $0.965$ & $0.002$ \\
    $4<z<7$ & $7.5\leq\log (M_\star/M_\odot)<8$ & $0.946$ & $0.004$ \\
    $4<z<7$ & $8\leq\log (M_\star/M_\odot)<9$ & $0.904$ & $0.013$ \\
    $4<z<7$ & $9\leq\log (M_\star/M_\odot)<12$ & $-0.510$ & $0.302$ \\
    $7<z<14$ & $6\leq\log (M_\star/M_\odot)<7$ & $0.482$ & $0.411$ \\
    $7<z<14$ & $7\leq\log (M_\star/M_\odot)<7.5$ & $0.965$ & $0.002$ \\
    $7<z<14$ & $7.5\leq\log (M_\star/M_\odot)<8$ & $0.981$ & $10^{-4}$ \\
    $7<z<14$ & $8\leq\log (M_\star/M_\odot)<9$ & $0.913$ & $0.011$ \\
    $7<z<14$ & $9\leq\log (M_\star/M_\odot)<12$ & $0.013$ & $0.981$ \\
    \hline
    \end{tabular}
    \caption{Pearson coefficients $r$ and their corresponding $p$-values for each environmental trend shown in Figure \ref{fig:ssfr_ovd} (geometric mean of burstiness SFR$_{10}$/SFR$_{100}$ against logarithmic density contrast $\log(1 + \delta)$). Each trend is specified by a stellar mass bin (second-to-left column) within a redshift bin (leftmost column).}
\end{table}

We define burstiness as the ratio of recent (10 Myr average) to past (100 Myr average) SFR, using the two timescale-averaged SFRs inferred by \texttt{synference} (SFR$_{10}$/SFR$_{100}$). This burstiness ratio is shown as a function of density contrast at fixed redshift and stellar mass in Figure \ref{fig:burst_ovd}. Like Figure \ref{fig:ssfr_ovd}, each panel represents a redshift bin, each line represents a mass bin within a redshift bin, and the burstiness ratio is reported as the geometric mean in bins of logarithmic density contrast $\log(1 + \delta)$. Like in Figure \ref{fig:ssfr_ovd}, the average individual uncertainties in (logarithmic) burstiness are shown for each bin in the lower subpanels. The results of the Pearson correlation test (Pearson coefficient $r$ and the corresponding $p$-value) for each trend shown in Figure \ref{fig:burst_ovd} is reported in Table \ref{tab:pearson_burst}.

Figure \ref{fig:burst_ovd} shows that, on average, SFHs become more bursty at higher redshifts and lower stellar mass, consistent with the findings of \cite{looser2023}. At $z < 2$ and high stellar mass ($M_{\star} > 10^{8}$), the burstiness ratio is $\sim1$ on average for all environments. At $z < 1$ and low stellar mass ($M_{\star} < 10^{7.5}$), burstiness trends positively with $\log(1 + \delta)$ ($r \sim 0.95$ on average). In the higher redshift bins ($z > 2$), burstiness trends positively with $\log(1 + \delta)$ in general at low to intermediate masses. Most notably, in the three highest redshift bins ($3 < z < 14$) environmental trends with burstiness have an average Pearson coefficient of $r \sim 0.95$ at masses $7 < \log(M_{\star}/M_{\odot} < 9)$, with all nine trends having statistical significance ($p \lesssim 0.01$ for each trend). These findings imply that denser environments correspond to bursty SFHs on average, particularly at high redshifts ($z \gtrsim 3$) and low to intermediate stellar masses ($10^7 M_{\odot} < M_{\star} < 10^9 M_{\star}$).

\section{Discussion}
\label{sec:discussion}

\subsection{Comparison with Previous Environmental Studies}
\label{subsec:discussion_literature}

Our results extend the established evolution of the galaxy--environment relation into the low-mass regime now accessible with JWST. HST studies with CANDELS found efficient environmental quenching among relatively massive galaxies at low and intermediate redshift, with the dependence of star formation on density weakening toward earlier times \citep{CANDELS_env2020}. COSMOS studies similarly find a transition from suppressed star formation in dense environments at low redshift to a weak or positive SFR--density relation by $z\sim2$--3 \citep{Shi2024,Taamoli2024}. Recent COSMOS-Web measurements extend this evolution to $z\sim7$ and show that the stellar mass--density relation remains positive even where the sSFR--density relation becomes weak \citep{COSMOS_env_2026}. A complementary JWST study of overdensities identified with BEACON finds decreasing sSFR and increasing quenched fraction with density at $z<2$, a weakening of these relations at $z\sim2$--3, and tentative enhancement of star formation in dense regions at higher redshift \citep{Sutanto2026, witten26b}. Our measurements agree with this broad evolution and suggest that its high-redshift behavior depends strongly on stellar mass and SFH timescale. At $z>2$, $\mathrm{SFR}_{10}/\mathrm{SFR}_{100}$ increases with density at $M_\star \lesssim 10^8\,M_\odot$, and at $z>4$ the trend is strongest at $7<\log(M_\star/M_\odot)<9$. The positive stellar mass--density relation in all of our redshift bins suggests accelerated galaxy assembly in overdense regions.

JWST observations increasingly find an excess of galaxies with evolved stellar populations in high-redshift overdensities \citep[e.g.,][]{morishita2025, deugenio2025, witten26b}. In the spectroscopically confirmed JADES overdensity at $z=5.4$, \cite{jakob_ovd_z5.4} found that overdensity members are systematically more massive and formed their stars earlier than galaxies at the same redshift outside the structure. The larger GOODS-N and GOODS-S search of \citet{jakob_ovd2024} identified overdensities extending to $z\sim8$, showing that substantial structure is already present within the JADES fields at these epochs. In GOODS-N, \cite{Sun2024} identified a filamentary structure around HDF850.1 containing more than one hundred H$\alpha$ emitters and inferred that a substantial fraction of the star formation at $z\simeq5.1$--5.5 occurs in overdense structures. At still earlier times, the $z\simeq10.5$ JADES overdensity studied by \cite{Wu2026} contains a large fraction of the star formation in GOODS-S over $10<z_{\rm phot}<12$ and shows a high incidence of close companions and substructure. Statistical JWST studies reach a similar conclusion. At $4.5<z<10$, \citet{Li2025} find enhanced SFR and sSFR in overdense regions. Individual structures at $z\approx6.7$--8.5 show a range of properties. \citet{hu2025} found a compact merger of at least five galaxies at $z=6.7$, \citet{fudamoto_sapphires_2026} found two close galaxy pairs in an overdensity at $z=8.47$, and \citet{osone2026} found that core members of a protocluster at $z=7.88$ have lower ionization than typical galaxies at similar redshifts. In contrast, members of a protocluster at $z=7.66$ have SFHs consistent with those of field galaxies \citep{witten2026}. These measurements suggest that environment already affects galaxy growth at early times, possibly through accelerated assembly, enhanced gas supply, and interactions within young overdensities, although the size of this effect varies between structures. 

Environmental effects on recent star formation are also seen at cosmic noon. Using SMILES NIRSpec spectroscopy and a JADES-based density field, \citet{yongda_densities_2025} found that galaxies in overdense regions at $1.0<z<3.1$ have a mean $\xi_{\rm ion}$ larger by a factor of 2.43, with the trend remaining after accounting for stellar mass and sSFR. Since $\xi_{\rm ion}$ responds strongly to young massive stars, this result connects naturally with the environmental dependence of $\mathrm{SFR}_{10}/\mathrm{SFR}_{100}$ found here. Galaxy interactions offer another link between environment and short-timescale changes in star formation. Interactions occur in all environments, but simulations predict more frequent mergers in protoclusters \citep{andrews2025}. Using CANUCS imaging of galaxies with $M_\star\sim10^8\,M_\odot$ at $z\sim4.7$--6.5, \citet{Asada2024} found that interacting galaxies more often have low H$\alpha$-to-UV ratios, which suggests that interactions enhance burstiness. The SMILES spectroscopy, CANUCS measurements, and our SFH analysis suggest that dense environments can affect the youngest stellar populations and the recent SFR well before long-lived environmental quenching becomes dominant. This also provides a natural connection between studies that find enhanced star formation in high-redshift overdensities and our stronger environmental trend in burstiness than in $\mathrm{sSFR}_{100}$.

The greater depth of JADES likely explains part of the difference between our measurements and earlier environmental studies. The CANDELS density maps of \citet{CANDELS_env2020} were constructed from galaxies with $H_{\rm F160W}\leq26$, and HST studies were therefore weighted toward substantially more massive galaxies. Here, the density field is traced with galaxies down to $m_{1\,\mu{\rm m}}<28.5$, while the SED analysis extends to $M_{\star}=10^6\,M_{\odot}$. 
This reaches the low- and intermediate-mass galaxies where we find the strongest environmental dependence of burstiness. At $z>3$, JADES is mass-complete only above $\log(M_{\star}/M_{\odot})\approx7.5$--8 \citep{simmonds_prospector2024}, so our lower-mass bins at these redshifts sample the brighter, more actively star-forming part of the population. The strongest high-redshift trends, at $7.5<\log(M_{\star}/M_{\odot})<9$, lie near or above this limit.
The JADES photometry also provides densely sampled NIRCam SEDs, including medium-band imaging, and substantially improved photometric-redshift constraints. Comparison with the NIRSpec spectroscopic sample shows that only $\sim5\%$ of objects have $|z_{\rm peak}-z_{\rm spec}|>0.15(1+z_{\rm spec})$ (see Figure \ref{fig:spec_vs_phot_z}). Since our density estimator distributes each galaxy among $z$-slices according to its photometric-redshift uncertainty, these improved redshifts reduce line-of-sight smoothing of physical structures. The combination of deeper imaging, better photometric redshifts, and a fainter tracer population allows the density field and galaxy properties to be measured in a regime that was difficult to reach with HST.

Our observational results suggest a continuous evolution in how environment affects galaxy growth. Dense regions host more massive galaxies at all redshifts, with a shallower relation at $z>7$, while their effect on star formation changes with cosmic time. At high redshift and low stellar mass, the strongest signal is associated with recent star formation, burstiness, interactions, and young stellar populations. Toward lower redshift and higher mass, suppression of sustained star formation becomes increasingly important. Models of protocluster formation predict a similar sequence, in which protocluster galaxies form a large share of cosmic star formation at early times and later assemble into clusters \citep{chiang2013, chiang2017}. 
This transition may reflect the timescale over which the gas supply responds to environment, as well as the growth of galaxies and their host halos.

\subsection{Physical Origin of the Environmental Trends}
\label{subsec:discussion_physics}

The environmental trends in our measurements may arise from the accelerated assembly of galaxies and halos in overdense regions. Biased regions of the density field collapse earlier, which can increase halo growth, gas accretion, and galaxy interaction rates. Semi-analytic models predict that star formation in protocluster galaxies peaks about $0.7$ Gyr earlier than in the field and declines earlier \citep{muldrew2018}, and IllustrisTNG predicts more frequent major mergers and elevated SFRs after mergers in protoclusters \citep{andrews2025}. At $z\gtrsim2$, cold streams can feed galaxies even in halos above the shock-heating scale of $\sim10^{12}\,M_\odot$ \citep{dekel2009}, so the massive halos in overdense regions can keep a large cold-gas supply. In this picture, dense environments accelerate stellar mass assembly while also increasing the frequency of mergers and fluctuations in gas supply, which can account for the positive mass--density relation and the stronger environmental dependence of recent star formation at high redshift.

The mass dependence of the burstiness trend may reflect how easily feedback and accretion move gas into and out of low-mass galaxies. In shallow potentials, stellar feedback can rapidly remove star-forming gas, and later accretion can restore the reservoir and restart star formation \citep{faucher2018}. Cosmological simulations predict repeated bursts and temporary quenching in low-mass galaxies at $z\gtrsim4$ \citep{ceverino2018, dome2024, gelli2025, mcclymont2025a}. \citet{dome2024} find these cycles at $M_{\star}\sim10^7$--$10^9\,M_{\odot}$ and $z=4$--8, close to the mass range where the environmental dependence of $\mathrm{SFR}_{10}/\mathrm{SFR}_{100}$ is strongest in our sample. 
JWST has identified galaxies in these phases, including recently quenched or mini-quenched systems \citep{Strait2023, looser2024, baker2025, covelo_paz2026, looser_OASIS} and rejuvenating systems \citep{Witten2025}. In low-mass galaxies at $z>4$, OASIS spectroscopy finds that these declines begin tens to $\sim$100 Myr before observation \citep{looser_OASIS_II}, within the window traced by $\mathrm{SFR}_{10}/\mathrm{SFR}_{100}$. Accretion and mergers can change on comparable timescales. The halo crossing time is $\sim0.1/H(z)$, or $\sim$140 Myr at $z=6$ \citep{dekel2013}, and in the FirstLight simulations, merging systems with $M_\star\gtrsim10^9\,M_\odot$ at $z=6$--9 have crossing times of $\sim$50 and $\sim$80 Myr for separations of 3 and 5 kpc \citep{nakazato2024}. Dense environments may increase the rate of these cycles through enhanced accretion and interactions, producing larger variations in recent SFR without a sustained enhancement over 100 Myr. 

Gas-rich mergers and disk instabilities offer one possible structural link between environment and bursty star formation. Both may be more common in dense regions, where simulations predict more major mergers \citep{andrews2025} and massive halos can still receive cold streams \citep{dekel2009}. In cosmological zoom-in simulations, these processes drive gas toward the galaxy center in a ``wet compaction'' event that produces a central starburst, followed by gas depletion and inside-out quenching; continued gas supply can repeat this cycle \citep{zolotov2015, tacchella2016a, lapiner2023, mcclymont2025}. \cite{baker25b} finds observational evidence of this inside-out formation in the early Universe ($z = 7.47$). If this process operates in overdense regions, bursty galaxies there would show disturbed or clumpy structures during the burst and more compact stellar cores afterward. Resolved morphologies of galaxies across environment can test this connection.

Whether a decline in star formation remains temporary may depend on the later gas supply. Once a halo of order $10^{12}\,M_{\odot}$ can sustain a stable virial shock, the hot circumgalactic medium suppresses cold-gas replenishment and allows quenching to persist \citep{dekel_birnboim2006}. In lower-mass halos, fresh accretion can continue to reach the galaxy after depletion or feedback, allowing repeated quenching and rejuvenation \citep[e.g.,][]{zhu2026}. Because halos in overdense regions may reach this stage earlier, the same accelerated assembly that promotes bursts at high redshift could also contribute to the environmental quenching we find for $M_{\star}>10^9\,M_{\odot}$ at $z<1$, alongside processes in groups and clusters that suppress gas replenishment.

\section{Summary}
\label{sec:Summary}

In this work, we sought to characterize the environmental trends in star formation and SFH burstiness across wide ranges of redshift ($0.1 < z < 14$) and stellar masses ($10^6 M_{\odot} < M_{\star} < 10^{12} M_{\odot}$) using JADES data in the GOODS-S field. To estimate stellar mass, star formation rate, and burstiness, we train a model via the package \texttt{synference} with similar methods to those presented in its introductory paper \citep{synference2026} to perform simulation-based inference (SBI) on the Kron photometry in the GOODS-S field. The model trains on $2 \times 10^6$ simulated galaxies generated through the \texttt{synthesizer} package, and infers stellar mass, dust attenuation, metallicity, mass-weighted age, timescale-averaged star formation rates (10 Myr and 100 Myr), as well as SFH parameters for the Dense Basis non-parametric SFH model \citep{DenseBasis2019} from 17 JWST/NIRCam photometric bands with the flexibility to account for missing filter coverage. For defining environment for each galaxy, we use a weighted Gaussian kernel density estimation method with boundary corrections in 283 separate ``$z$-slices'' of fixed comoving width (35 Mpc), with weights assigned to each galaxy based on the fraction of its photometric redshift PDF that lies within a given $z$-slice. We define density contrast $\delta = \sigma / \bar{\sigma} - 1$ for each galaxy, where $\bar{\sigma}$ is the average KDE for the $z$-slice in which the galaxy's most probable photometric redshift ($z_{\rm peak}$) lies. We characterize environmental trends using $\log(1 + \delta)$.

Our main results are as follows:
\begin{itemize}
    \item Simulation-based inference techniques can be successfully used on wide-scale survey photometry for stellar mass and SFR recovery that varies in the number of filter detections, as opposed to previous SBI techniques that seek to impute missing photometry, by sampling from different combinations of filter detections during training.
    \item  For galaxies with $M_{\star} > 10^6 M_{\odot}$, our SBI model accurately infers the stellar mass, mass-weighted age, timescale-averaged star formation rates (SFR$_{10}$ and SFR$_{100}$), and for high-SNR observations, dust attenuation (see Figure \ref{fig:model_performance}). The model struggles to accurately infer metallicity (due to the dust-age-metallicity degeneracy) and Dense Basis SFH parameters (different parameters can produce similar or same SFHs). 
    \item When applied to real observations in the GOODS-S, the SBI model can accurately reproduce Kron photometry based on its inferred parameter posteriors for observations with high SNR, but SED recovery becomes inaccurate at lower SNR (see Figure \ref{fig:PPC}).
    \item Stellar mass trends positively with $\log(1 + \delta)$ at all redshifts, with the stronger trends at lower redshifts (see Figure \ref{fig:st_mass_ovd}).
    \item Evidence for environmental quenching is only apparent for galaxies with high ($M_{\star} > 10^8 M_{\odot})$ masses at low ($z < 2$) redshifts. At redshifts $2 < z < 3$, specific star formation on 100 Myr timescales trends positively with $\log(1 + \delta)$ at most masses, but these trends weaken at higher ($z > 3$) redshifts (see Figure \ref{fig:ssfr_ovd}).
    \item  Burstiness, defined as the ratio SFR$_{10}$/SFR$_{100}$, increases at higher redshifts and lower stellar masses. At $z < 2$, burstiness trends positively with $\log(1 + \delta)$ for low mass ($M_{\star} < 10^{7.5} M_{\odot}$) galaxies. At higher redshifts, there are positive trends with burstiness at most stellar masses (see Figure \ref{fig:burst_ovd}), with the strongest positive trends at $z > 4$ for masses $10^7 M_{\odot} < M_{\star} < 10^{9} M_{\odot}$. 
    \item The environmental trends presented here are consistent with numerous results from high-redshift galaxy simulations and models of galaxy formation in the early Universe (for a discussion, see Section \ref{sec:discussion}).
\end{itemize}

JWST has allowed us to push our understanding of the environmental effects on galaxy evolution across cosmic time to higher redshifts and lower masses. Future works may involve inferring burstiness in a spatially-resolved, pixel-by-pixel manner to isolate where in the galaxy bursty star formation occurs in dense environments. Training more advanced SBI models on simulated galaxies with less restrictive assumptions on ionization parameters and excape fractions, as well as including AGN emission, might improve inference of SED parameters. Follow-up with future surveys, such as the Roman Space Telescope's High-Latitude Wide-Area Survey (HLWAS), can expand our galaxy samples to more accurately characterize environmental trends. Repeating the analysis done in this paper but for environmental trends in morphological properties and AGN fractions can further our understanding of dense environments on galaxy formation. 

\begin{acknowledgments}
T.S. gratefully acknowledges productive correspondence with Thomas Harvey regarding the training of SBI models with \texttt{synference}. The authors acknowledge helpful comments from Jakob Helton, William Baker, and Callum Whitten. The authors are grateful for coordination of paper timelines with the authors of Mengistu et al. (submitted), which explores the effect of local environments on deviations from the SFMS in JADES over $1 < z < 8$ and is complementary to the results of this work. 

T.S., Y.Z., M.J.R., and K.H.\ acknowledge support from JWST/NIRCam contract to the University of Arizona NAS5-02105. A.J.B. acknowledges funding from the "FirstGalaxies" Advanced Grant from the European Research Council (ERC) under the European Union’s Horizon 2020 research and innovation programme (Grant agreement No. 789056). Q.D. acknowledges support from a PhD studentship awarded by Trinity College, University of Cambridge. Y.N. acknowledges the Flatiron Research Fellowship. The Flatiron Institute is a division of the Simons Foundation. 

This project made use of lux supercomputer at UC Santa Cruz, funded by NSF MRI grant AST 1828315. This material is based upon High Performance Computing (HPC) resources supported by the University of Arizona TRIF, UITS, and Research, Innovation, and Impact (RII) and maintained by the UArizona Research Technologies department. We respectfully acknowledge the University of Arizona is on the land and territories of Indigenous peoples. Today, Arizona is home to 22 federally recognized tribes, with Tucson being home to the O’odham and the Pascua Yaqui. The University strives to build sustainable

This work is based on observations made with the NASA/ESA/CSA James Webb Space Telescope. The data were obtained from the Mikulski Archive for Space Telescopes at the Space Telescope Science Institute, which is operated by the Association of Universities for Research in Astronomy, Inc., under NASA contract NAS 5-03127 for JWST.

JADES DR5 includes NIRCam data from JWST programs 1176, 1180, 1181, 1210, 1264, 1283, 1286, 1287, 1895, 1963, 2079, 2198, 2514, 2516, 2674, 3215, 3577, 3990, 4540, 4762, 5398, 5997, 6434, 6511, and 6541. The authors acknowledge the teams of programs 1895, 1963, 2079, 2514, 3215, 3577, 3990, 6434, and 6541 for developing their observing program with a zero-exclusive-access period.
\end{acknowledgments}

\bibliography{main}{}
\bibliographystyle{aasjournalv7}

\appendix 
\twocolumngrid

\begin{figure*}
    \centering
    \includegraphics[width=1\linewidth]{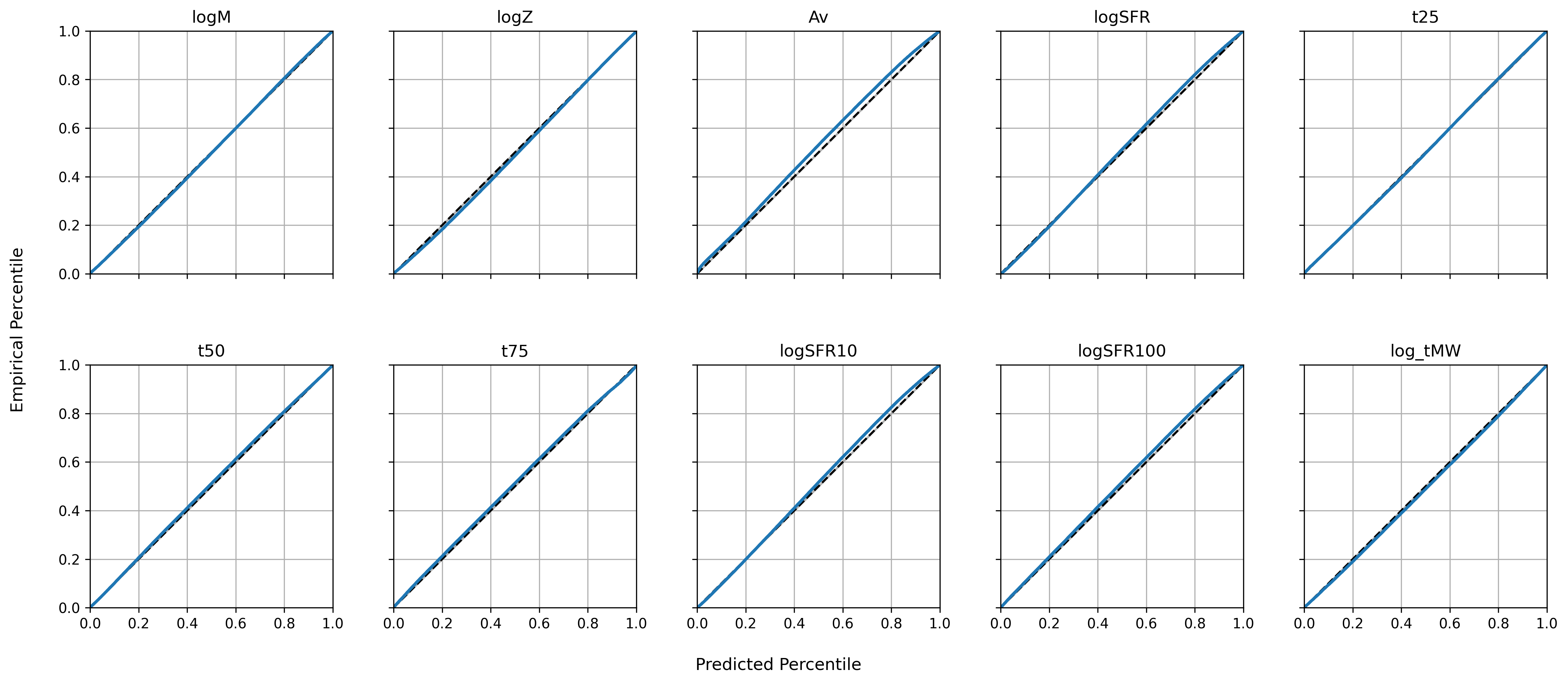}
    \caption{For each parameter inferred by our SBI model (stellar mass logM, metallicity logZ, dust attenuation Av, instantaneous SFR logSFR, quantile times t25/t50/t75, timescale-averaged SFRs logSFR10 and logSFR100, mass-weighted age log\_tMW), the 'coverage' is plotted, showing unbiased estimates. For each parameter, the expected coverage probability is on the $x$-axis, and the empirical coverage (the actual percentage of true values within a predicted interval) is on the $y$-axis. The ideal 1:1 line is shown in each panel as the black, dotted line, while the actual coverage for each parameter (computed during model validation) is given by the blue, solid line.}
    \label{fig:param_coverage}
\end{figure*}

\begin{figure*}
    \centering
    \includegraphics[width=1\linewidth]{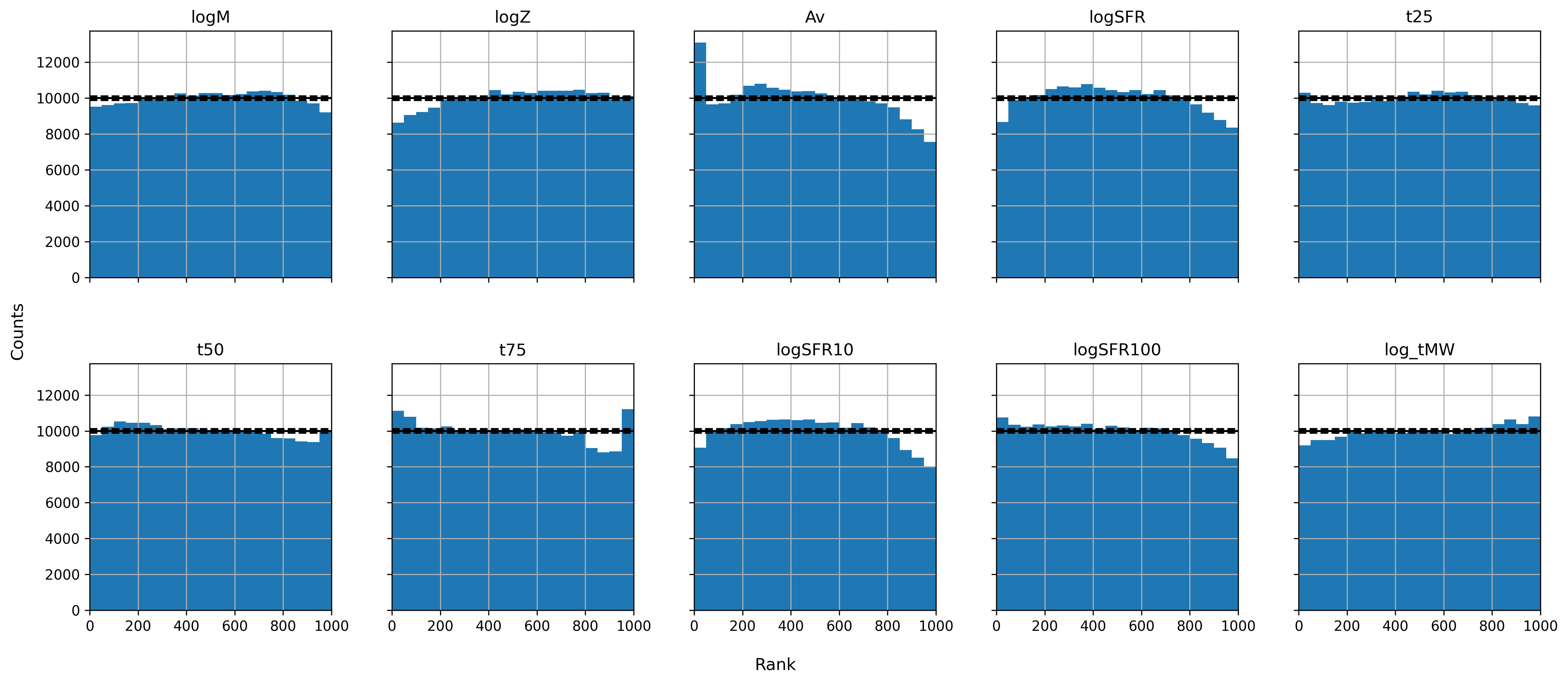}
    \caption{For each parameter inferred by our SBI model (stellar mass logM, metallicity logZ, dust attenuation Av, instantaneous SFR logSFR, quantile times t25/t50/t75, timescale-averaged SFRs logSFR10 and logSFR100, mass-weighted age log\_tMW), a ``ranks'' histogram is shown. This plots the rank of the true values of the simulated parameters from the model library relative to sorted samples from the model's posterior distributions. A flat histogram (shown as the black, dotted horizontal line in each panel) is ideal, as a flat histogram indicates that the true values are statistically indistinguishable from the samples predicted by the model.}
    \label{fig:ranks}
\end{figure*}

\section{Machine Learning Metrics for the SBI Model}
\label{app:ML_metrics}

This appendix contains diagnostic plots for our SBI model, made and output during training via \texttt{synference}. Refer to Section \ref{subsec:SBI} for a description of the model, its training, and its inferred parameters.

\begin{figure}
    \centering
    \includegraphics[width=1.0\linewidth]{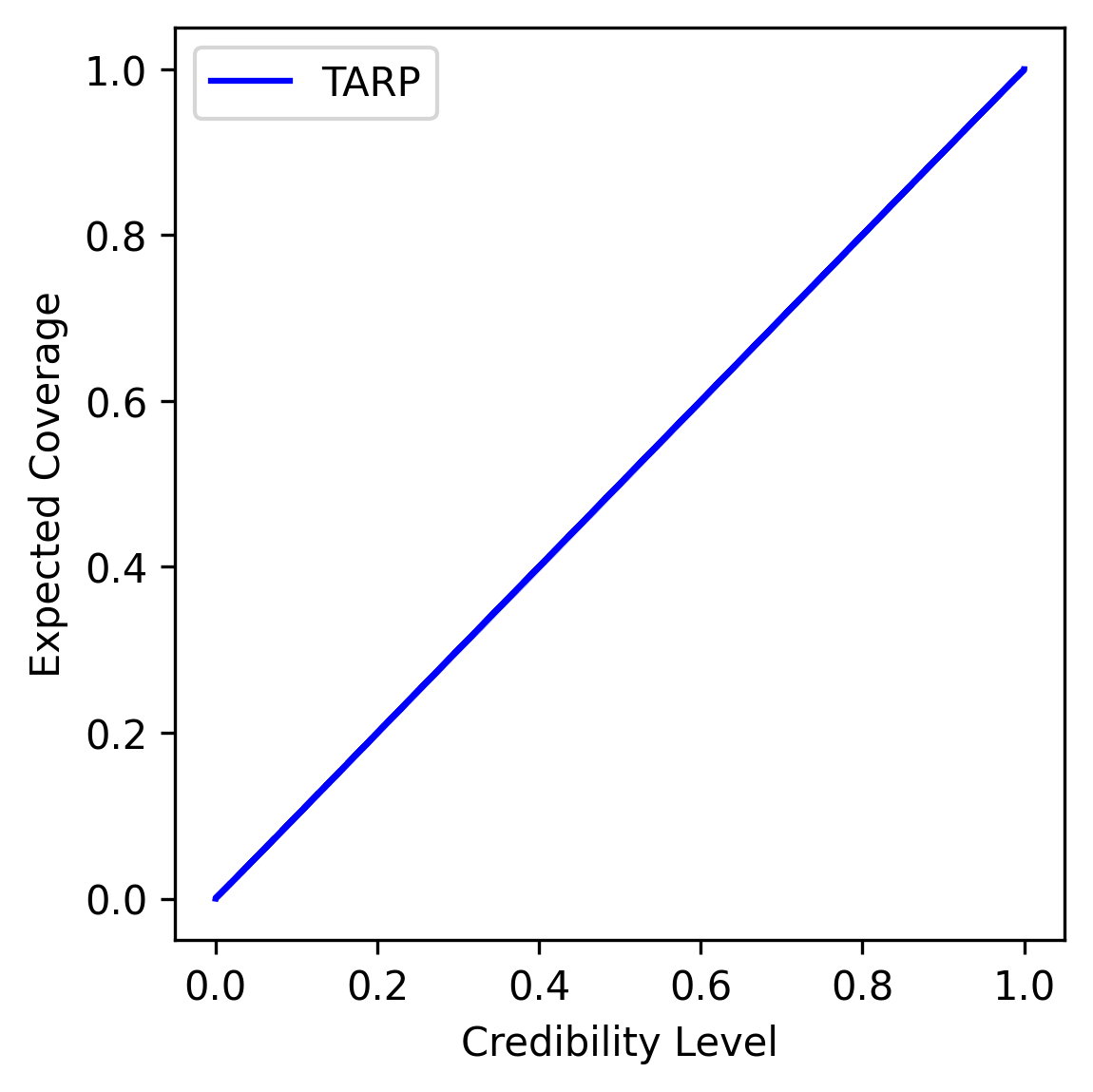}
    \caption{`Tests of Accuracy with Random Points' \citep[TARP;][]{lemos2023} for our SBI model. This evaluates the average coverage of the model across the entire distribution of training data. The 1:1 line is ideal.}
    \label{fig:TARP}
\end{figure}

Figure \ref{fig:param_coverage} shows the coverage of each of the SBI model's inferred parameters, with each panel showing the expected percent coverage (``predicted percentile'') against the actual coverage (``empirical percentile'') for a given model parameter. The 1-to-1 lines are ideal. In Figure \ref{fig:ranks}, a ranks histogram is shown for each parameter inferred by the model, with a flat histogram showing the ideal case where true values are statistically indistinguishable from those predicted by the model. Figure \ref{fig:TARP} shows the ``Tests of Accuracy with Random Points'' (TARP) for our SBI model, which evaluates the coverage of the model across the training data. The blue line is in accordance with the 1:1 ideal relation between the expected coverage and credibility level, which shows that our model has sufficiently covered the training data.

\section{Comparison to JADES DR5 Stellar Population Catalog}
\label{app:qiao_comparison}

\begin{figure}
    \centering
    \includegraphics[width=1\linewidth]{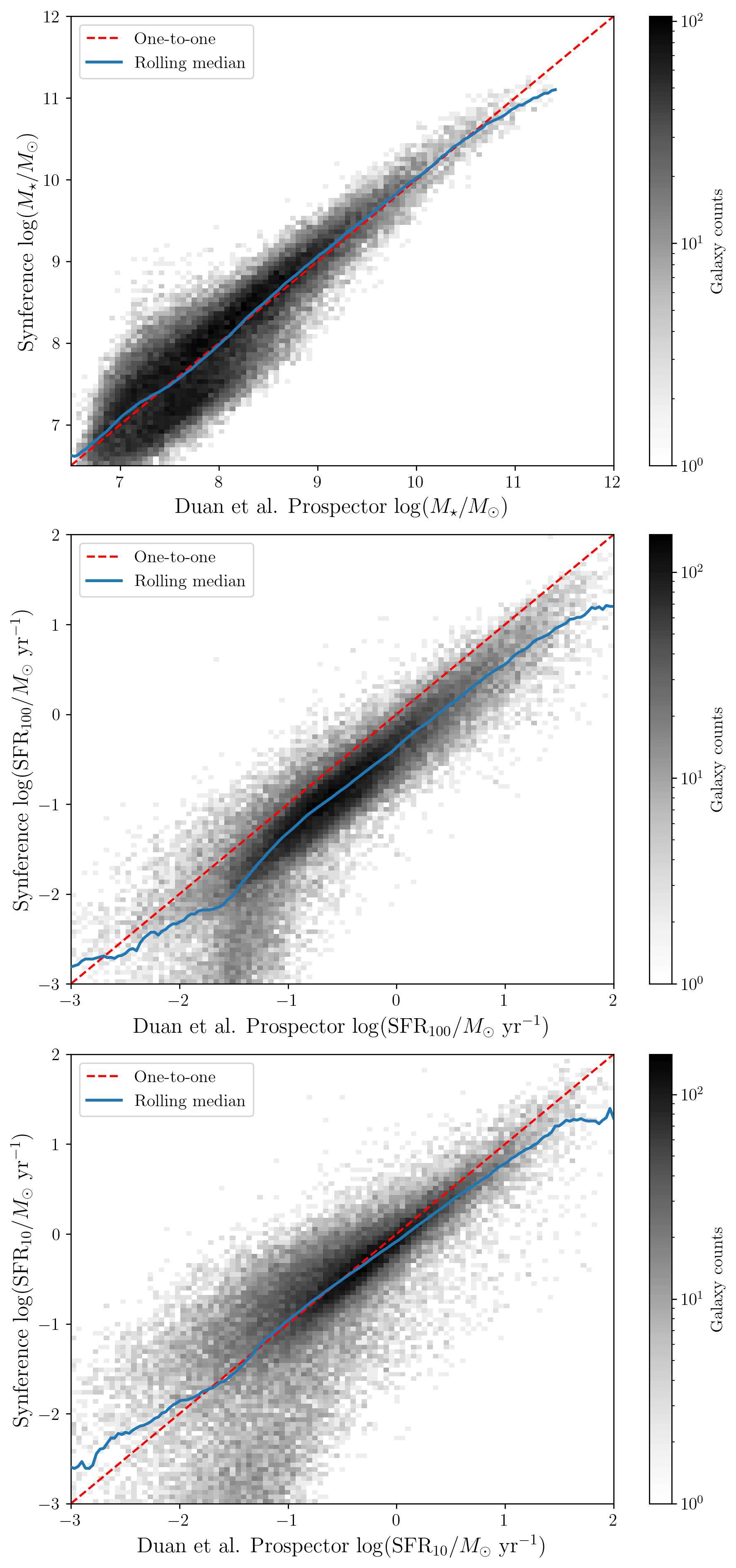}
    \caption{For each galaxy in our final inference catalog, we cross-match its JADES ID with that of the JADES DR5 Stellar Population Catalog \citep{QiaoCatalog2026}. For galaxies with a fiducial redshift within 15\% of the median redshift inferred by Prospector for the Stellar Population catalog, we compare the median inferred parameter from our \texttt{synference} model (y-axis) against the median inferred parameter from the Stellar Population Catalog (x-axis) for stellar mass (top panel), SFR$_{100}$ (middle panel) , and SFR$_{10}$ (bottom panel), all on logarithmic scales. The galaxies are shown as density maps with logarithmic counts as shown by the colorbars. The one-to-one line is given by the red, dotted line, while the rolling median of the \texttt{synference} inferred medians is given by the blue solid line.}
    \label{fig:qiao_comparison}
\end{figure}

Here, we present a brief comparison between our inferred SED parameters from \texttt{synference} and those of the JADES DR5 Stellar Population Catalog \citep{QiaoCatalog2026}, which infers many of the same SED parameters via \texttt{prospector} \cite{prospector}. We cross-match galaxies from our inference catalog (Section \ref{subsec:selection}) via their JADES DR5 ID with those in the Stellar Population Catalog. For the three main parameters used in our analysis, stellar mass $\log(M_{\star}/M_{\odot})$, SFR$_{10}$, and SFR$_{100}$, we provide a direct comparison between the median inferred values from our catalog and the Stellar Population Catalog in Figure \ref{fig:qiao_comparison} for every cross-matched galaxy that has its fiducial redshift ($z_{\rm peak}$) within 15\% of the median redshift inferred by \texttt{prospector}.

Our stellar mass (top panel) is in good agreement with the Stellar Population Catalog, as the rolling median is consistent with the 1-to-1 line across the whole range of stellar mass. For SFR$_{100}$, even though the slopes are roughly the same, there is a systematic offset between the rolling median and the 1-to-1 line, possibly due to the fact our model only uses NIRCam filters and \cite{QiaoCatalog2026} uses HST and MIRI filters when available. For SFR$_{10}$ (bottom panel), the 1-to-1 line corresponds to the rolling median above 0.01 $M_{\odot}$ yr$^{-1}$.

\end{document}